# Thickness-dependent recoil-ion transport and collection from α-emitting thin films: Geant4-based simulation and modelling framework with experimental validation

Names of the authors: Lauren E. REED[1]*, Christoph E. DÜLLMANN[1,2,3], Dennis RENISCH[1,2], Jean VELTEN[1], Clemens ZIRBES[1]

Title: Thickness-dependent recoil-ion transport and collection from α-emitting thin films: Geant4-based simulation and modelling framework with experimental validation

Affiliation(s) and address(es) of the author(s): [1] Department Chemie - Standort TRIGA, Johannes Gutenberg-Universität Mainz, 55099 Mainz, Germany. [2] Helmholtz-Institut Mainz, 55099 Mainz, Germany. [3] GSI Helmholtzzentrum für Schwerionenforschung GmbH, 64291 Darmstadt, Germany.

E-mail address of the corresponding author: lreed@uni-mainz.de

# Thickness-dependent recoil-ion transport and collection from α-emitting thin films: Geant4-based simulation and modelling framework with experimental validation

Lauren E. Reed[a,*], Christoph E. Düllmann[a,b,c], Dennis Renisch[a,b], Jean Velten[a], Clemens Zirbes[a]

[a] *Department Chemie – Standort TRIGA, Johannes Gutenberg-Universität Mainz, 55099 Mainz, Germany*

[b] *Helmholtz-Institut Mainz, 55099 Mainz, Germany*

[c] *GSI Helmholtzzentrum für Schwerionenforschung GmbH, 64291 Darmstadt, Germany*

* *Corresponding author: lreed@uni-mainz.de (L.E. Reed).*

## ABSTRACT

Thin α-emitting recoil-ion sources provide access to rare and short-lived nuclides produced as daughter recoil ions during radioactive decay. Their efficient collection is important for subsequent experimental investigations. Recoil collection efficiency is the fraction of daughter recoil ions that escape the source layer, reach the collection assembly, and are retained within it. A detailed understanding of recoil-ion transport enables optimisation of source production and collection apparatus design to maximise recoil escape and collection rates, particularly when high yields are required. It also enables predictions of recoil-ion escape and collection efficiencies when direct experimental determination is impractical, as for the low-energy nuclear isomer $^{235m}U$. The coupled transport processes exhibit different source-thickness dependences, making overall collection efficiency difficult to represent using a single function. Here, separate mathematical functions, motivated where possible by the underlying transport physics, are fitted to discrete Geant4 simulations of $^{224}Ra$ and $^{235m}U$ recoil escape, transmission to the collection assembly, and retention within it, as functions of $^{239}Pu$ layer thickness. These functions are combined to predict total recoil collection efficiency. The predicted total $^{224}Ra$ recoil collection efficiencies are validated against experimental measurements from seven $^{228}Th$-spiked $^{239}Pu$ recoil-ion sources. The model reproduces the measured thickness dependence, with six of seven measurements agreeing with predictions within 1.5 combined standard uncertainties. Subsequent application to $^{235m}U$ recoil ions demonstrates the framework’s wider applicability. This framework provides a physically interpretable description of thickness-dependent recoil-ion transport and enables quantitative collection efficiency predictions for source and apparatus optimisation and systems where direct experimental determination is impractical.

## 1. Introduction

Thin-film α-recoil-ion sources provide access to daughter nuclides produced by radioactive decay, which can subsequently be collected for measurement and analysis. Such sources typically consist of a thin layer of radioactive material deposited on a supporting substrate, e.g. a silicon wafer or a metallic substrate. The efficiency of recoil collection depends on both recoil escape from the source layer and the subsequent transmission of the recoil ions to and their retention in the collection assembly. These processes are influenced by source thickness, recoil birth position and direction, recoil energy loss and scattering within the source layer, interactions with the substrate, and the material and geometry of the collection assembly. Understanding these coupled processes is important for optimising source production and collection-system design to maximise recoil escape and collection rates and for predicting the number of recoil ions available for subsequent measurements. This is particularly relevant when production rates are low, the half-lives of the recoil nuclides are short, or the efficiency of subsequent measurements is low. In such cases, high recoil-collection yields are desirable, while direct determination of the collection efficiency may be difficult or impractical.

One particularly challenging application is the collection of the low-energy nuclear isomer $^{235m}U$, the second-lowest known nuclear isomer, which can be produced as an α-decay recoil ion from thin recoil-ion sources of $^{239}Pu$ ($t_{1/2}$ = 24110(30) a, α-decay branching ratio, $b_α$ ≈ 99 %) (Browne and Tuli, 2014; Reed et al., 2026a). $^{235m}U$ has an excitation energy of 76.74(2) eV and deexcites through a highly converted E3 transition (conversion coefficient $\alpha \approx 10^{21}$) (Ponce et al., 2018). This deexcitation produces an internal-conversion (IC) electron with a kinetic energy of only a few tens of electronvolts (Panov, 1997; Shigekawa et al., 2018; Zhudov et al., 1979). Direct determination of the $^{235m}U$ recoil collection efficiency is impractical because its deexcitation is not readily detectable using conventional electron-detection methods owing to the very low kinetic energy of the emitted IC electrons. Furthermore, the resulting $^{235}U$ ground state ($t_{1/2} = 7.04(1) \cdot 10^8$ a) is too long-lived for α-spectrometric quantification (Browne and Tuli, 2014). The Detection of Internal Conversion Electrons (DICE) prototype apparatus (Reed et al., 2023) and its recent upgrade, DICE 2.0 (Reed et al., 2026b), were commissioned at Johannes Gutenberg University Mainz, Germany, for the detection of these electrons following the collection of $^{235m}U$ from thin $^{239}Pu$ recoil-ion sources.

Reliable predictions of $^{235m}U$ recoil collection efficiency are therefore important for interpreting DICE 2.0 measurements and assessing the performance of the recoil-ion sources. However, recoil transport involves several coupled processes that exhibit different thickness dependences, making it difficult to adequately represent the total collection efficiency using a single mathematical function. Detailed Monte Carlo simulations can describe recoil trajectories and interactions for a specified source thickness, but performing high-statistics simulations at every thickness is computationally inefficient when a continuous description of the thickness dependence is required. A practical alternative is to develop thickness-dependent functions that describe the individual stages of recoil collection and combine them to predict the overall collection efficiency. This allows simpler mathematical functions to be selected for the individual efficiency components, with their functional forms motivated, where possible, by the underlying transport physics. The combined model thus accounts for the coupled transport processes while allowing the effects of source-layer transport, substrate interactions, transmission to the collection assembly, and collection-assembly retention to be examined separately. To our knowledge, no specialised framework employing such an approach has been reported for continuously predicting recoil escape and total collection efficiencies as functions of source thickness for recoil ions in the sub-100 keV energy range. Geant4 is particularly well suited to this approach compared with conventional ion-transport simulation software focused on transport within materials, because it supports complex 3D geometries, allows the selection and tailoring of current, advanced physics models appropriate to the energy range of interest, and contains nuclear data for elements beyond uranium (Agostinelli et al., 2003; Allison et al., 2006; Allison et al., 2016).

In this work, a practical thickness-dependent recoil-transport and collection framework is developed using discrete Geant4 simulations. Since recoil escape involving substrate interactions is governed by additional physical processes, including substrate backscattering and absorption, its thickness dependence differs from that of recoil escape without substrate intersection. To accommodate these differences in the modelling, the simulated recoil-ion population is separated into two mutually exclusive populations: recoil ions that do not intersect the substrate and those that intersect it. Separate mathematical functions describe the conditional escape efficiencies of these populations, which are recombined according to their respective thickness-dependent population fractions to give the total recoil escape function. Transmission to the collection assembly and retention within it are then modelled as successive conditional probabilities, giving the total collection efficiency as the product of the combined components. The resulting simulation and modelling framework provides a general approach to analysing and predicting thickness-dependent recoil transport and collection from α-emitting thin films, including systems for which direct experimental efficiency measurements are not feasible.

For experimental validation, $^{224}Ra$ daughter recoil ions ($t_{1/2}$ = 3.6319(23) d, $b_α$ = 100 %) from $^{239}Pu$ recoil-ion sources spiked with $^{228}Th$ ($t_{1/2}$ = 1.9125(9) a, $b_α$ = 100 %) were used as an experimentally measurable surrogate for $^{235m}U$ (Singh and Singh, 2015). The $^{224}Ra$ recoil kinetic energy (KE = 96.6 keV) is close to that of $^{235m}U$ (KE = 86.2 keV), making it a suitable experimental proxy for validating the simulation and subsequent modelling of the DICE 2.0 recoil collection process (Shigekawa et al., 2016). The framework is first applied to $^{224}Ra$, for which the individual simulated efficiency components and their thickness dependence are examined, and the predicted total collection efficiency is compared with experimental measurements. Alternative Geant4 physics configurations are also investigated to assess the sensitivity of the predicted efficiencies to the treatment of low-energy scattering and stopping (Appendix A). Finally, the experimentally validated framework is independently applied to simulated $^{235m}U$ recoil ions, enabling thickness-dependent predictions of $^{235m}U$ recoil collection efficiency for DICE 2.0. In previous work focusing primarily on the preparation and characterisation of $^{239}Pu$, $^{240}Pu$, and $^{228}Th$-spiked $^{239}Pu$ recoil-ion sources, the framework presented here was used to predict the daughter $^{235m}U$ and $^{224}Ra$ recoil escape efficiencies and corresponding recoil escape rates. These findings, together with extensive source characterisation and morphological investigations, were used to assess recoil-ion source performance (Reed et al., 2026a).

## 2. Materials and methods

### *2.1. Recoil-ion source preparation and characterisation*

The seven recoil-ion sources used for experimental validation were selected from a previously prepared batch of $^{228}$Th-spiked $^{239}$Pu recoil-ion sources produced by molecular plating (MP) (Parker and Falk, 1962) and characterised in detail by Reed et al. (2026a). All seven sources were approximately 22 mm in diameter, deposited on 25 mm diameter single-side polished Si substrates with a thickness of 525 µm, and air-dried following plating. Their activities, decay-corrected to the start of recoil collection, and reconstructed source-layer thicknesses are listed in Table 1. Source-layer thicknesses were reconstructed from radiographic activity distributions using α-activity measurements, decay-chain modelling, and assumed layer densities, with a density of 4.0 g $cm^{-3}$ adopted for plutonium formate. The reconstructed values therefore represent effective source-layer thicknesses under the assumed layer composition. The $^{239}$Pu activities ranged from 0.34(5) to 266(24) kBq, while the $^{228}$Th-spike activities ranged from 0.83(9) to 2.0(4) kBq. The corresponding reconstructed source thicknesses spanned 6.4(9)–149(13) nm. Further details of source preparation, morphological characterisation and thickness reconstruction are provided in Reed et al. (2026a). The three thickest sources (> 99 nm) exhibited substantial cracking and partial delamination; this morphology is particularly relevant to interpreting the self-sputtering measurements discussed in Section 3.2. Source 23 also showed incomplete surface coverage. All remaining sources were largely morphologically continuous and homogeneous.

**Table 1:** $^{228}$Th and $^{239}$Pu activities and reconstructed source-layer thicknesses for the $^{228}$Th-spiked $^{239}$Pu recoil-ion sources used for experimental $^{224}$Ra recoil-ion collection measurements. Activities are decay-corrected to the start of recoil collection. All sources were molecular plated on Si substrates and air-dried. Source IDs follow the nomenclature of Reed et al. (2026a), where further details of source preparation and characterisation are provided.

| Source ID | $^{228}$Th Activity [kBq] | $^{239}$Pu Activity [kBq] | Thickness [nm] |
| --- | --- | --- | --- |
| 23 | 1.10(12) | 0.34(5) | 6.4(9) |
| 24 | 1.27(14) | 27.7(23) | 15.2(12) |
| 25 | 0.83(9) | 45(4) | 24.7(23) |
| 26 | 1.05(16) | 82(7) | 45(4) |
| 27 | 1.45(12) | 192(20) | 100(10) |
| 28 | 1.5(8) | 196(15) | 115(9) |
| 29 | 2.0(4) | 266(24) | 149(13) |

## *2.2. Geant4 recoil-collection simulation and efficiency modelling*

The framework describes total recoil collection efficiency as the product of three sequential efficiency components: escape from the source layer, transmission to the collection assembly conditional on source escape, and retention within the assembly conditional on transmission. For the modelling of source escape, the simulated recoil-ion population is further divided into two mutually exclusive populations according to whether the recoil ions intersect the substrate, allowing substrate-related transport effects to be analysed separately. Thickness-dependent functions are fitted to the corresponding Geant4-simulated efficiency components and combined to provide continuous predictions of the individual efficiency components and total collection efficiency across the simulated source-thickness range.

The framework is first evaluated for $^{224}Ra$ recoil ions and its predicted total collection efficiencies are compared with experimental measurements from $^{228}Th$-spiked $^{239}Pu$ recoil-ion sources. Following this experimental validation, the framework is independently applied to simulated $^{235m}U$ recoil ions to examine its applicability to a second recoil nuclide and describe the corresponding thickness-dependent transport behaviour. The simulated $^{235m}U$ results and fitted models are presented in the Supplementary Information, while predictions at experimentally relevant source thicknesses and their application to the DICE 2.0 electron-detection efficiency determination are presented in Reed et al. (2026b).

### *2.2.1. Geant4 per-thickness recoil-collection simulation and efficiency calculation*

The Geant4 simulation reproduced the experimental source–collection assembly geometry, materials, and vacuum conditions. Experimental details can be found in Reed et al. (2026b). The $^{239}Pu$ source layer was represented as $^{239}Pu(COOH)_3$, with a density of 4.0 g $cm^{-3}$, consistent with the thickness model described by Reed et al. (2026a). The contributions of the $^{235}U$ daughter nuclide, $^{228}Th$ and its daughter nuclides (for the spiked-source simulations) were neglected in the layer composition because their mass fractions relative to $^{239}Pu$ were negligible. Simulations were performed over a $^{239}Pu$ source-layer thickness range encompassing the experimental sources used for efficiency prediction. Parent decays ($^{228}$Th for $^{224}$Ra and $^{239}$Pu for $^{235m}$U) were randomly generated at uniformly distributed positions throughout the source layer, with isotropic emission directions and daughter-recoil-ion momenta opposite to those of the emitted α-particles. For $^{235m}$U, $10^5$ recoil histories were generated at each source thickness on a Si substrate. The $^{224}$Ra simulations used $10^5$ recoil histories per source thickness for the Si substrate, while $(2.5–5.0)·10^4$ histories were run per source thickness for the Ti, Ta and U substrates to investigate substrate-dependent recoil escape behaviour. Substrates were chosen to span a range of substrate-to-recoil mass ratios, allowing the influence of substrate collision kinematics on recoil escape from the source to be examined. Low-energy ion transport and radioactive decay physics were enabled, with electronic stopping and multiple scattering (MSC) included in the primary physics configuration (i). Two alternative Geant4 physics configurations, (ii) and (iii), were also investigated for $^{224}$Ra recoil ions to assess the influence of different treatments of low-energy scattering and stopping on recoil transport. Details of the alternative physics configurations, their associated efficiency modelling, and the corresponding results and discussion are provided in Appendix A. Sub-nanometre step lengths were used. At each discrete simulated source thickness, $T$, recoil histories were classified according to their intersection history with the source, substrate, and collection assembly. The corresponding per-thickness efficiencies, $\eta^{\mathrm{sim}}(T)$, defined below, are direct Monte Carlo estimates. All efficiencies are dimensionless probabilities between 0 and 1; percentages are used only for presentation.

For each $T$, the total recoil escape efficiency, $\eta_{\mathrm{esc}}^{\mathrm{sim}}$, was defined as the fraction of all generated recoil ions that crossed the source-layer surface facing the collection assembly at least once, irrespective of any subsequent re-entry into the layer, and is given by

$$\eta_{\mathrm{esc}}^{\mathrm{sim}}(T) = \frac{N_{\mathrm{esc}}(T)}{N_{\mathrm{birth}}(T)}, \tag{1a}$$

where $N_{\mathrm{esc}}$ is the number of recoil ions crossing the collection-assembly-facing surface of the Pu source layer, and $N_{\mathrm{birth}}$ is the total number of generated recoil events in the corresponding simulation.

The generated recoil histories were divided into two mutually exclusive cohorts according to whether they intersected the substrate at least once: non-substrate-intersecting ($\mathrm{ns}$) and substrate-intersecting ($\mathrm{s}$). Their respective conditional escape efficiencies were defined as the fractions of each cohort that escaped through the exposed source surface facing the collection assembly at least once, irrespective of any subsequent re-entry into the layer, and are given by

$$\eta_{\text{esc, ns}}^{\text{sim}}(T) = \frac{N_{\text{esc, ns}}(T)}{N_{\text{ns}}(T)} \tag{1b}$$

and

$$\eta_{\text{esc, s}}^{\text{sim}}(T) = \frac{N_{\text{esc, s}}(T)}{N_{\text{s}}(T)}, \tag{1c}$$

where $N_{\text{ns}}$ and $N_{\text{s}}$ are the corresponding cohort populations, while $N_{\text{esc, ns}}$ and $N_{\text{esc, s}}$ are the numbers of successfully escaped recoil ions within the respective cohorts. The two cohorts form a complete partition of the simulated recoil-ion population, such that $N_{\text{ns}} + N_{\text{s}} = N_{\text{birth}}$ at each $T$. The corresponding cohort fractions, $f$, were calculated relative to the total generated recoil-ion population as follows:

$$f_{\text{ns}}(T) = \frac{N_{\text{ns}}(T)}{N_{\text{birth}}(T)} \tag{1d}$$

and

$$f_{\text{s}}(T) = \frac{N_{\text{s}}(T)}{N_{\text{birth}}(T)}. \tag{1e}$$

The cohort fractions were calculated directly from the simulated populations and satisfy $f_{\text{ns}} + f_{\text{s}} = 1$ at each $T$. The total escape efficiency can therefore also be expressed as the cohort-weighted sum of the two conditional efficiencies:

$$\eta_{\text{esc}}^{\text{sim}}(T) = \left(f_{\text{ns}}(T)\eta_{\text{esc, ns}}^{\text{sim}}(T)\right) + \left(f_{\text{s}}(T)\eta_{\text{esc, s}}^{\text{sim}}(T)\right). \tag{1f}$$

The non-substrate-intersecting cohort isolates recoil transport within the Pu layer, where electronic stopping reduces recoil energy and elastic nuclear collisions alter trajectories and contribute to angular straggling (Lindhard et al., 1963).

The substrate-intersecting cohort includes transport through the Pu layer to the substrate, possible backscattering or absorption at the substrate, and any subsequent transport through the Pu layer after backscattering. Transport within the Pu layer is governed by the same factors as for the non-substrate-intersecting cohort. At the substrate, for keV heavy ions, substrate backscattering (sometimes referred to as reflection or large-angle scattering) depends strongly on the substrate-to-recoil mass ratio (Bøttiger et al., 1971). For fixed recoil mass and energy over the investigated mass ratio range, Bøttiger et al. (1971) experimentally observed an increase in backscattering probability with increasing substrate-to-recoil mass ratio. In the present simulations, the recoil ion does not reach the substrate at a single fixed energy or incidence angle; the preceding transport through the Pu layer determines both. Successful substrate-assisted escape contributes to the escape efficiency only if the recoil ion retains sufficient energy and a favourable trajectory to traverse the remaining layer and reach the exposed surface. Backscattering may also occur more than once for the same recoil nucleus.

Figure 1 illustrates the transport pathways associated with these two mutually exclusive recoil-ion populations. The probability of source escape generally decreases with increasing source thickness because a recoil nucleus has a longer transport distance before reaching the exposed surface; however, the thickness dependence also reflects changes in nuclear scattering, residual energy and, where applicable, substrate intersection. Thus, source escape represents the outcome of these competing factors.

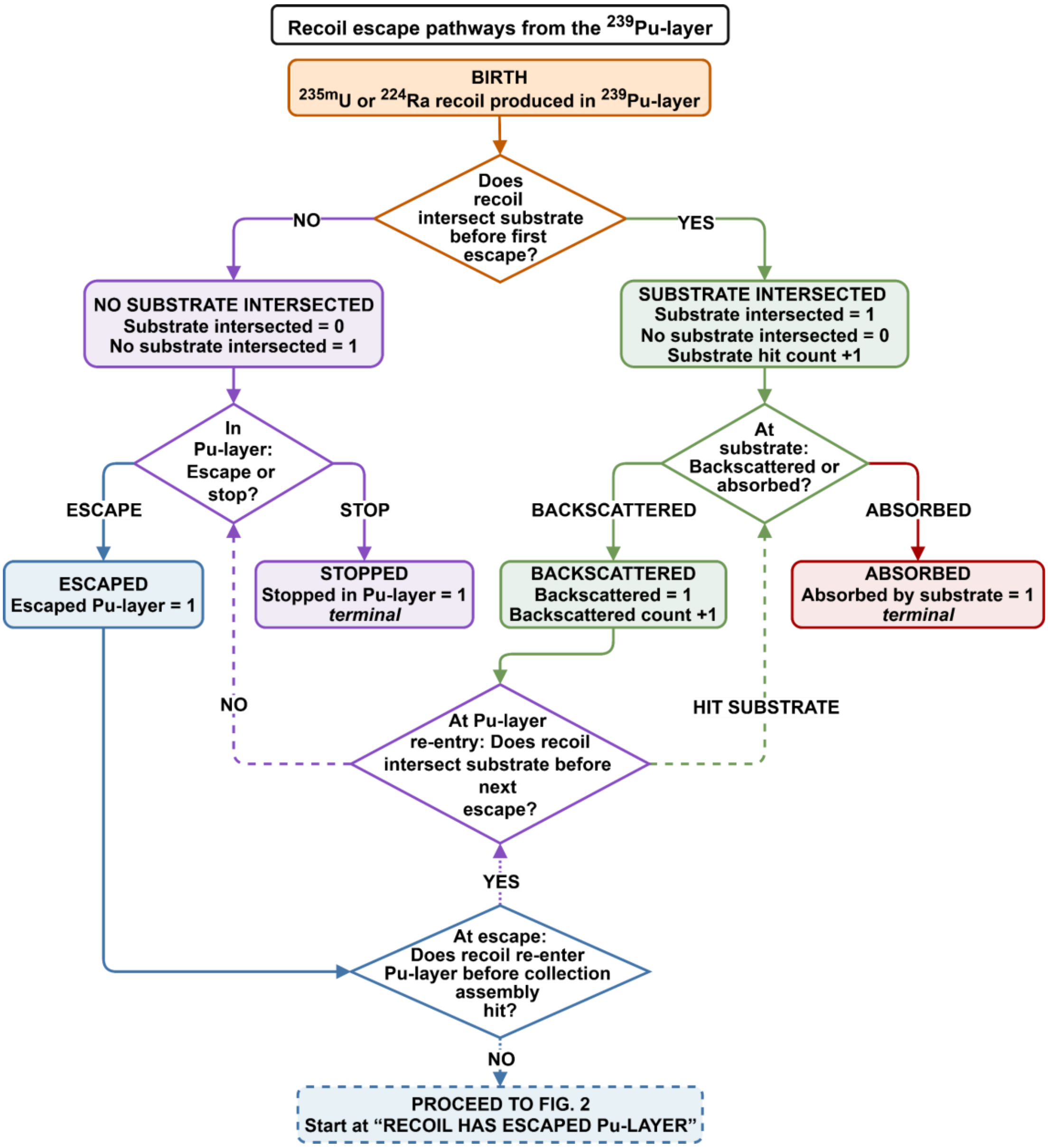

**Figure 1:** Schematic of the transport pathways associated with the two recoil-ion populations considered in the simulation for a thin Pu source layer deposited on a thick substrate. A recoil ion born within the Pu layer may either escape directly through the exposed source surface or stop in the Pu layer without ever intersecting the substrate. Alternatively, it may reach the substrate, where it may be absorbed or backscattered. After substrate backscattering, the recoil ion may re-enter the Pu layer and undergo

further transport before either intersecting the substrate again, escaping through the exposed surface, or being stopped in the layer.

Following source escape, a recoil ion was classified as “transmitted” if its trajectory intersected the collection assembly at least once. The term transmission efficiency is used rather than geometric efficiency because it accounts for both geometric acceptance and any other losses during transport between the source and collection assembly, such as those associated with deexcitation or other changes in trajectory not accounted for by geometric acceptance. The transmission efficiency at each source thickness was defined conditionally on source escape as

$$\eta_{\text{trans}}^{\text{sim}}(T) = \frac{N_{\text{trans}}(T)}{N_{\text{esc}}(T)}, \tag{1g}$$

where $N_{\text{trans}}$ is the number of escaped recoil ions that intersected the collection assembly. A transmitted recoil ion was classified as “retained” if it ultimately came to rest within the collection assembly. The retention efficiency was defined conditionally on the transmitted population as

$$\eta_{\text{ret}}^{\text{sim}}(T) = \frac{N_{\text{ret}}(T)}{N_{\text{trans}}(T)}, \tag{1h}$$

where $N_{\text{ret}}$ is the number of transmitted recoil ions that ultimately came to rest within the collection assembly. A recoil ion could intersect the collection assembly multiple times (transmitted hits) before being retained or stopped elsewhere. Retention is also expected to depend on the mass ratio between the assembly material and the recoil ion, analogous to the collision kinematics governing substrate interactions. At each intersection with the collection assembly, the recoil ion may be transmitted and not retained (backscattered) or transmitted and retained (absorbed), with the backscattering probability expected to exhibit a similar dependence on mass ratio to that described by Bøttiger et al. (1971). The possible post-escape transport pathways are illustrated in Figure 2.

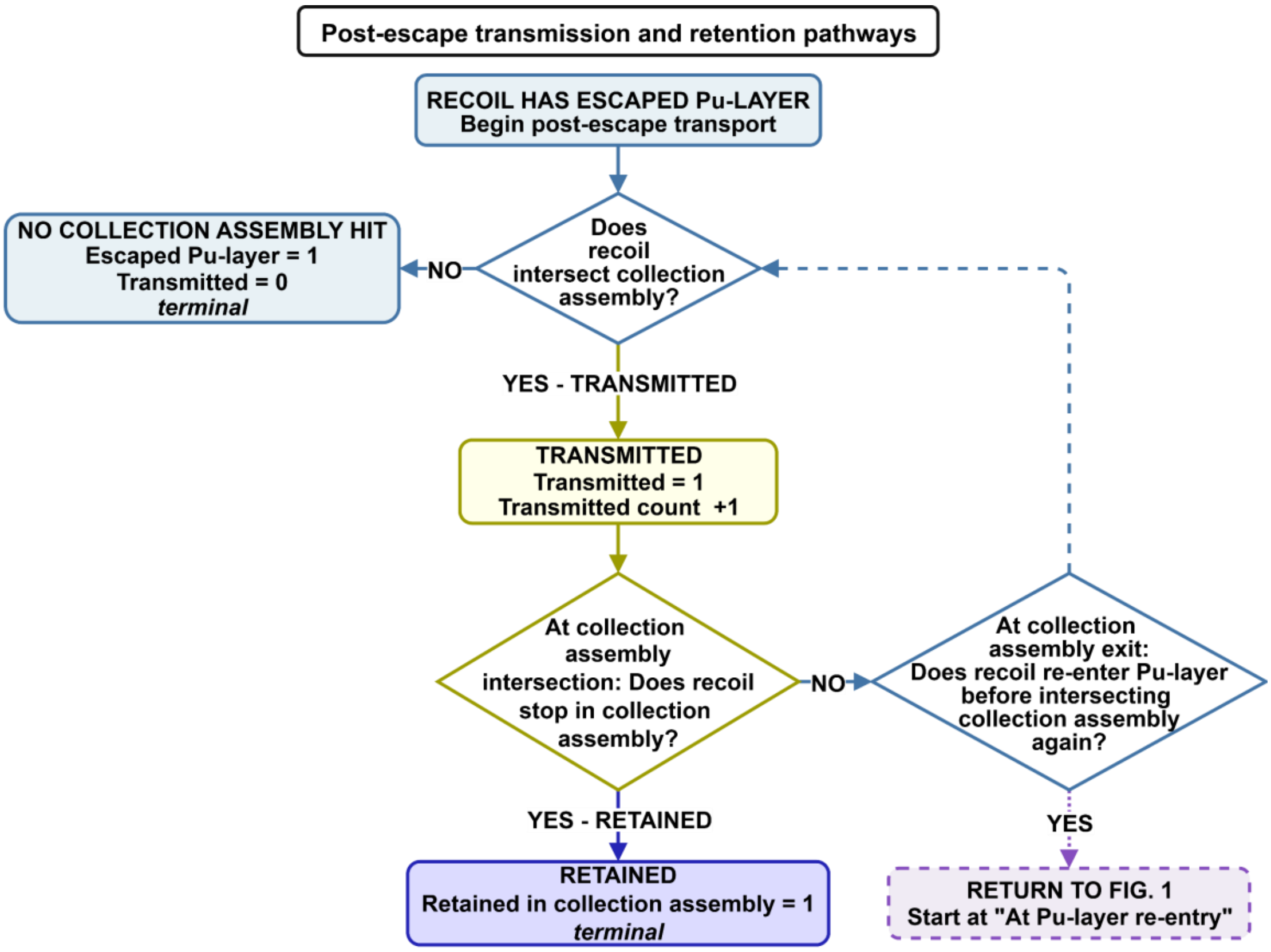

**Figure 2:** Schematic of post-escape recoil transmission and retention pathways. A recoil ion that escaped the Pu source layer is classified as transmitted when it intersects the collection assembly at least once. A transmitted recoil ion is classified as retained when it ultimately comes to rest within the collection assembly. A recoil ion may intersect the collection assembly multiple times before being retained or otherwise stopped.

The three stages represent sequential conditional probabilities: escape relative to all generated recoil ions, transmission relative to the escaped population, and retention relative to the transmitted population. The total collection efficiency is consequently given by the product of these three efficiencies:

$$\eta_{\text{collect}}^{\text{sim}}(T) = \eta_{\text{esc}}^{\text{sim}}(T)\eta_{\text{trans}}^{\text{sim}}(T)\eta_{\text{ret}}^{\text{sim}}(T). \tag{1i}$$

This factorisation follows from the conditional probability definitions and does not require statistical independence between the stages.

For pointwise reporting, a Jeffreys-stabilised binomial estimator was used to reduce boundary effects for efficiencies close to zero or unity, giving

$$\tilde{\eta}(T) = \frac{k(T) + 0.5}{N(T) + 1}, \tag{1j}$$

where $k$ is the appropriate success count and $N$ is the corresponding trial population. The corresponding pointwise statistical uncertainty was estimated using the binomial

standard error:

$$\sigma_{\eta}(T) = \sqrt{\frac{\tilde{\eta}(T)\left(1-\tilde{\eta}(T)\right)}{N(T)}}. \tag{1k}$$

### *2.2.2. Thickness-dependent efficiency modelling*

Geant4 simulations provide estimates of the individual recoil collection efficiency components at discrete source thicknesses. To obtain continuous descriptions of the thickness dependence of each efficiency component, separate mathematical functions, denoted by $\eta^{\mathrm{fit}}(T;\theta)$, were fitted to the simulated efficiency components. Here, $\theta$ denotes the vector of parameters associated with the corresponding model, with its subscript identifying the corresponding efficiency component. Fits were performed using the underlying success and trial counts rather than the calculated efficiency estimates, thereby accounting for differences in Monte Carlo statistics among thicknesses. These functions provide compact, physically interpretable representations of the simulated behaviour and enable predictions at thicknesses between those explicitly simulated. Model functions were evaluated for source thicknesses $T \geq 0.35$ nm, corresponding to the monolayer-scale lower physical thickness bound adopted in this work and by Reed et al. (2026a). The efficiency modelling described below corresponds to the primary physics configuration (i), with modifications for configurations (ii) and (iii) described in Appendix A.1.

The non-substrate-intersecting escape efficiency was modelled using a depth-dependent error-function survival kernel, motivated by projected-range distributions and longitudinal range straggling (Segrè, 1953). The escape probability, $P_{\mathrm{esc,\,ns}}$, of a recoil ion born at depth $z$ below the exposed source surface is given by

$$P_{\mathrm{esc,\,ns}}(z; R_{50}, \sigma_{\mathrm{R}}) = \frac{1}{2}\,\mathrm{erfc}\left[\frac{z-R_{50}}{\sqrt{2}\sigma_{\mathrm{R}}}\right]. \tag{2a}$$

Here, $R_{50}$ is the birth depth corresponding to a 50 % kernel escape probability and $\sigma_{\mathrm{R}}$ controls the width of the survival transition and represents an effective range-straggling parameter. The corresponding variance is ${\sigma^2}_{\mathrm{R}}$. For a uniformly populated source of thickness $T$, the depth-dependent kernel was averaged over $0 \leq z \leq T$, such that

$$\bar{P}_{\mathrm{esc,\,ns}}(T; R_{50}, \sigma_{\mathrm{R}}) = \frac{1}{T}\int_{0}^{T} P_{\mathrm{esc,\,ns}}(z)\,\mathrm{d}z. \tag{2b}$$

The resulting depth-averaged survival probability was then raised to a phenomenological shape exponent and scaled by a thin-layer limiting amplitude to obtain the fitted non-substrate-intersecting escape efficiency:

$$\boxed{\eta_{\text{esc, ns}}^{\text{fit}}(T;\theta_{\text{ns}}) = \varepsilon_{\text{ns}}\left[\bar{P}_{\text{esc, ns}}(T)\right]^{m_{\text{ns}}}}, \tag{2c}$$

where $\varepsilon_{\text{ns}}$ is the thin-layer limiting amplitude. The dimensionless transport-shape exponent $m_{\text{ns}}$ accommodates deviations from the idealised Gaussian-range and ballistic projection kernel assumptions embodied in the survival kernel and is therefore not interpreted as a direct microscopic collision or scattering parameter. Two characteristic source-thickness quantities were derived from the fitted curve: the 50 % escape thickness, $T_{50,\text{ns}}$, and the effective transition width, $\sigma_{T,\text{ns}}$. The former corresponds to the source thickness at which the fitted escape efficiency decreases to 50 %, while the latter is defined as half the source-thickness interval over which the fitted escape efficiency decreases from 84 % to 16 %. If the requested efficiency level exceeded the maximum efficiency attainable within the modelled source-thickness range, the monolayer-scale lower thickness bound of 0.35 nm was used for the corresponding characteristic thickness.

The substrate-intersecting cohort combines transport through the Pu layer, substrate collisions, possible backscattering or absorption, and subsequent transport through the remaining layer. This combination of processes cannot be adequately represented by the single-range survival kernel used for the non-substrate-intersecting cohort. An empirical stretched-exponential function was therefore used to describe this conditional escape efficiency:

$$\boxed{\eta_{\text{esc, s}}^{\text{fit}}(T;\ \theta_{\text{s}}) = \varepsilon_{\text{s}}\exp\left[-\left(\frac{T}{L_{\text{s}}}\right)^{m_{\text{s}}}\right]}, \tag{3}$$

where $\varepsilon_{\text{s}}$ is the thin-layer limiting amplitude, $L_{\text{s}}$ is the characteristic thickness at which the exponential factor reaches $\exp^{-1}$, and $m_{\text{s}}$ is a dimensionless transport-shape exponent. The fitted parameters describe the aggregate thickness-dependent behaviour of this cohort rather than individual microscopic processes. The corresponding $T_{50,\text{ s}}$ and $\sigma_{\text{T, s}}$ were also derived from the fitted curve.

The total escape efficiency was obtained by combining the two fitted conditional escape efficiencies using their corresponding simulation-derived cohort fractions:

$$\boxed{\eta_{\text{esc}}^{\text{fit}}(T;\theta_{\text{esc}}) = \left(f_{\text{ns}}^{\text{interp}}(T)\eta_{\text{esc, ns}}^{\text{fit}}(T;\theta_{\text{ns}})\right) + \left(f_{\text{s}}^{\text{interp}}(T)\eta_{\text{esc, s}}^{\text{fit}}(T;\theta_{\text{s}})\right)}. \tag{4}$$

These fractions were linearly interpolated between simulated thicknesses to provide a continuous representation while preserving their unity sum. The total escape efficiency was not fitted independently, avoiding additional fitting parameters and retaining the physical decomposition into the two conditional escape components.

Transmission and retention efficiencies were each modelled using exponential approach-to-saturation functions, given respectively by

$$\boxed{\eta_{\mathrm{trans}}^{\mathrm{fit}}(T;\theta_{\mathrm{trans}}) = t_\infty - (t_\infty - t_0)\exp\left(-\frac{T}{L_{\mathrm{t}}}\right)} \tag{5}$$

and

$$\boxed{\eta_{\mathrm{ret}}^{\mathrm{fit}}(T;\theta_{\mathrm{ret}}) = r_\infty - (r_\infty - r_0)\exp\left(-\frac{T}{L_{\mathrm{r}}}\right)}. \tag{6}$$

For transmission, $t_0$ and $t_\infty$ represent the thin-layer limiting and saturation efficiencies, respectively, while $L_{\mathrm{t}}$ characterises the thickness scale of the transition. At $T = L_t$, the model has completed approximately $1 - \exp^{-1}$ of its total change between $t_0$ and $t_\infty$. The retention model uses the corresponding parameters $r_0$, $r_\infty$ and $L_{\mathrm{r}}$.

The total collection efficiency was obtained from the product of the fitted escape, transmission, and retention efficiencies:

$$\boxed{\eta_{\mathrm{collect}}^{\mathrm{fit}}(T;\theta_{\mathrm{esc}},\theta_{\mathrm{trans}},\theta_{\mathrm{ret}}) = \eta_{\mathrm{esc}}^{\mathrm{fit}}(T;\theta_{\mathrm{esc}})\eta_{\mathrm{trans}}^{\mathrm{fit}}(T;\theta_{\mathrm{trans}})\eta_{\mathrm{ret}}^{\mathrm{fit}}(T;\theta_{\mathrm{ret}})}. \tag{7}$$

It was not fitted independently, introducing no additional fitting parameters and maintaining consistency with the sequential conditional-probability definition.

Model parameters were estimated by minimising the binomial negative log-likelihood using the simulated success and trial counts (Agresti, 2002). Parameter uncertainties for the escape models were estimated using non-parametric bootstrap resampling of the simulated per-thickness data to assess the robustness of the proposed escape models to the thickness-dependent data (Efron and Tibshirani, 1994). For transmission and retention, binomial bootstrap resampling was performed at each simulated source thickness, preserving the conditional trial populations, with the corresponding success counts resampled to account for the progressively smaller populations at each stage (Efron and Tibshirani, 1994). Predictive uncertainties were calculated by propagating fitted-parameter covariance through each model (finite-difference Jacobian; delta method) (Oehlert, 1992) and combining the resulting parameter uncertainty with empirical residual scatter in quadrature.

### *2.3. Experimental recoil-ion collection determination*

Experimental recoil-ion collection measurements were performed using DICE 2.0, as described in Reed et al. (2026b). The collection assembly for recoil implantation was positioned beneath the recoil-ion source in vacuum. All seven $^{228}Th$-spiked $^{239}Pu$ sources listed in Table 1 were used for $^{224}Ra$ recoil collections, with collection periods of approximately three days. Separate collection assemblies were used for each measurement to prevent residual activity from previously collected $^{224}$Ra and its daughters influencing subsequent measurements. To assess the reproducibility of the experimental total collection efficiencies, collections were performed four times for source 26 and twice for source 24. The following sections describe the determination of experimental $^{224}$Ra recoil collection efficiencies, the associated $^{239}$Pu self-sputtering analysis, and the comparison of measured and model-predicted $^{224}$Ra collection efficiencies to validate the recoil-transport framework.

### *2.3.1. Experimental $^{224}$Ra recoil collection efficiency and $^{239}$Pu self-sputtering yield*

Following each $^{224}$Ra collection, the complete collection assembly (foil and holder) was transferred to an α-spectrometer (Canberra Alpha Analyst with ORTEC Si PIPS detector, 450 mm$^2$ active area, 21 keV energy resolution (FWHM)), with the transfer time recorded for decay correction. The entire assembly was measured because recoil ions can be retained in both the foil and holder. This is consistent with the collection-assembly definition used in the simulations. The DICE 2.0 recoil collection geometry employed in the present work for $^{224}$Ra collection is identical to that employed for $^{235m}$U collection prior to IC-electron measurements (Reed et al., 2026b). Background spectra were acquired and subtracted for each measurement, and activity calibration was performed using a 288(14) Bq $^{241}$Am calibration source. Peak fitting and decomposition were performed using a dedicated α-spectrum analysis program developed at JGU, described in Reed et al. (2026a). The measured $^{224}$Ra activity was decay-corrected to the end of the collection period using the recorded transfer time, giving $A_{\mathrm{Ra}}^{\mathrm{meas}}(t)$.

The reference $^{224}$Ra activity, $A_{\mathrm{Ra}}^{\mathrm{ref}}(t)$, corresponding to 100 % collection, was calculated using the two-member Bateman equation:

$$A_{\mathrm{Ra}}^{\mathrm{ref}}(t) = A_{\mathrm{Th}}^{\mathrm{meas}}(0) \frac{\lambda_{\mathrm{Ra}}}{\lambda_{\mathrm{Th}} - \lambda_{\mathrm{Ra}}} \left( \exp^{-\lambda_{\mathrm{Ra}} \Delta t} - \exp^{-\lambda_{\mathrm{Th}} \Delta t} \right), \tag{8a}$$

where $\lambda_{\mathrm{Th}}$ and $\lambda_{\mathrm{Ra}}$ are the decay constants of $^{228}$Th and $^{224}$Ra, respectively, $\Delta t$ is the collection duration, and $A_{\mathrm{Th}}^{\mathrm{meas}}(0)$ is the measured $^{228}$Th activity at the start of collection, as determined from the source activity measurements described in Reed et al. (2026a). This reference assumes that no $^{224}$Ra was initially present in the collection assembly and that every $^{224}$Ra recoil ion produced by $^{228}$Th decay during collection was implanted and retained within the assembly.

The experimental total $^{224}$Ra recoil collection efficiency was then calculated as the ratio of measured to reference activity:

$$\eta_{\text{collect}}^{\text{meas}} = \frac{A_{\text{Ra}}^{\text{meas}}(t)}{A_{\text{Ra}}^{\text{ref}}(t)}. \tag{8b}$$

This accounts for losses during source escape, transmission to the collection assembly and retention within it. Uncertainties were propagated and included measured activities and timing intervals.

During α-decay, the heavy daughter recoil ion, with an initial kinetic energy of 96.6 keV for $^{224}\text{Ra}$ or 86.2 keV for $^{235\text{m}}\text{U}$, transfers energy to atoms in the source layer through nuclear collisions, producing atomic-displacement cascades (Robinson and Torrens, 1974). When these cascades develop sufficiently close to the exposed source surface, $^{239}\text{Pu}$ atoms may be displaced with enough energy to escape the source layer (Bastrikov et al., 2012). The contribution of the α-particle to atomic displacement is comparatively small (Bastrikov et al., 2012). The number of $^{239}\text{Pu}$ atoms retained within the collection assembly, $N_{\text{Pu}}(t)$, was determined from post-collection α-spectrometry. The corresponding collection rate was calculated by dividing this number by the collection duration:

$$R_{\text{Pu}}^{\text{collect}} = \frac{N_{\text{Pu}}(t)}{\Delta t}. \tag{9a}$$

The source-emission rate was estimated by correcting for transmission and retention losses:

$$R_{\text{Pu}}^{\text{emit}} = \frac{R_{\text{Pu}}^{\text{collect}}}{\eta_{\text{trans}} \times \eta_{\text{ret}}}, \tag{9b}$$

where the transmission efficiency, $\eta_{\text{trans}}$, was approximated using the saturation transmission efficiency obtained from the $^{224}\text{Ra}$ recoil collection simulations; the investigated sources were within the thickness regime where transmission efficiency had reached saturation. The retention efficiency, $\eta_{\text{ret}}$, was assumed to be unity for the low-energy sputtered $^{239}\text{Pu}$ population, expected to have kinetic energies of a few hundred electronvolts (Bastrikov et al., 2012).

The emission and collection rates were normalised to the total source α-activity to obtain the number of $^{239}\text{Pu}$ atoms emitted or collected per source α-decay:

$$Y_{\text{Pu}} = \frac{R_{\text{Pu}}}{A_{tot}(t)}. \tag{9c}$$

The yields were additionally normalised to the exposed source area, $S_{\text{source}}$, to obtain yield densities:

$$\psi_{\text{Pu}} = \frac{Y_{\text{Pu}}}{S_{\text{source}}}. \tag{9d}$$

This analysis assumes that $^{239}\text{Pu}$ and $^{228}\text{Th}$ deposit identically in the molecular plating process, so that the total source α-activity provides a representative normalisation of recoil-induced displacement processes (Runke et al., 2014). The exposed source area was obtained from the source characterisation described by Reed et al. (2026a). Corresponding area-normalised emission and collection rates were calculated as follows:

$$\phi_{\mathrm{Pu}} = \frac{R_{\mathrm{Pu}}}{S_{\mathrm{source}}}. \tag{9e}$$

### *2.3.2. Experimental validation of the total $^{224}Ra$ recoil collection efficiency model*

The recoil-transport framework was validated by comparing the model-predicted total $^{224}\mathrm{Ra}$ recoil collection efficiencies with experimental measurements from the seven $^{228}\mathrm{Th}$-spiked $^{239}\mathrm{Pu}$ sources listed in Table 1. The continuous total collection-efficiency model, obtained by combining the fitted efficiency components described in Section 2.2.2, was evaluated at each experimentally relevant source thickness.

For each source, the model-prediction uncertainty included contributions from fitted-parameter covariance, residual scatter between the discrete Geant4 simulations and the continuous model, and propagation of the source-thickness uncertainty. These contributions were combined with the experimental collection-efficiency uncertainty to determine the combined uncertainty for the comparison. Residuals were calculated as the difference between measured and predicted efficiencies and expressed in percentage points. Standardised residuals were obtained by dividing these residuals by their corresponding combined standard uncertainties. Agreement was assessed from the residual magnitudes, their mean and root-mean-square (RMS) residual, and any systematic dependence on source thickness. Where repeat experimental measurements were available, their consistency was assessed and uncertainty-weighted means were used for the experimental comparison. This comparison provides experimental validation of the combined thickness-dependent total collection framework over the experimentally investigated source-thickness range. However, because the experimental measurements determine only total collection efficiency, they do not independently validate the individual escape, transmission and retention efficiencies. The total collection efficiencies predicted using the alternative physics configurations described in Appendix A.1 were also compared with experimental data in the same manner.

Following experimental validation against $^{224}\mathrm{Ra}$ collection measurements, the framework was independently applied to simulated $^{235\mathrm{m}}\mathrm{U}$ recoil-ion populations by repeating the same simulation, population classification and thickness-dependent fitting procedures. This provided continuous thickness-dependent descriptions of $^{235m}$U total recoil escape, transmission, retention and total collection efficiencies. The simulated results and fitted models are presented in the Supplementary Information and have been used to predict recoil escape efficiencies at experimentally relevant $^{239}$Pu source thicknesses for source-performance assessment (Reed et al., 2026a) and total recoil collection efficiencies for DICE 2.0 IC-electron detection-efficiency determination (Reed et al., 2026b).

# 3. Results and discussion

## *3.1. Geant4 recoil-collection simulation and efficiency modelling results*

The following sections present the discrete Geant4 recoil-collection efficiencies for $^{224}$Ra and $^{235m}$U, together with the continuous thickness-dependent models fitted to the simulated efficiencies. The main-text discussion focuses on $^{224}$Ra, for which simulations were performed using Si, Ti, Ta and U substrates to examine substrate-dependent recoil transport and to provide the basis for experimental validation of the total collection-efficiency model. The $^{235m}$U simulations, performed using a Si substrate, demonstrate the application of the same framework to a second recoil nuclide; the corresponding simulated efficiencies and fitted thickness-dependent models are presented in the Supplementary Information, with the relevant figures and tables referenced alongside the $^{224}$Ra results. In general, the $^{235m}$U results follow the same thickness-dependent trends as the $^{224}$Ra results for the Si substrate, although numerical differences arise from differences in recoil-ion properties, including their initial kinetic energies. Consequently, these results are not discussed in the same depth here, as the overall conclusions regarding thickness-dependent recoil transport remain similar.

### *3.1.1. Geant4 per-thickness recoil-collection simulation and efficiency results*

The discrete Geant4 simulations at varying source thicknesses provided the recoil histories used to calculate the escape, transmission, retention and total collection efficiencies defined in Section 2.2.1. The resulting efficiencies for $^{224}$Ra and $^{235m}$U simulations on Si substrates are summarised in Tables S1 and S2 of the Supplementary Information, respectively. Additional $^{224}$Ra simulations using Ti, Ta and U substrates showed similar overall thickness dependence, but revealed substrate-dependent differences that arise predominantly from the escape component and are discussed in the following sections.

As a basic check of the transport implementation, the simulated stopping behaviour of $^{224}$Ra recoil ions in the Pu layer was also compared with the results obtained using a Geant4 reference example. The comparison showed close agreement in the mean true track length (280(37) nm for the reference and 279(1) nm in the present simulations), projected range (1.73(13) and 1.74(9) nm, respectively), and transverse dispersion (12.96 nm and 12.60(15) nm, respectively; no uncertainty was reported for the reference value). Figure S1 shows the simulated probabilities of the different $^{224}$Ra recoil-ion transport outcomes in the source layer for the Si substrate, complementing the schematic presented in Figure 1.

### *3.1.2. Recoil-ion escape efficiency modelling*

Figure 3 shows the simulated $^{224}$Ra recoil escape efficiencies for the two mutually exclusive cohorts defined in Section 2.2.1: recoil ions that never intersect the substrate (ns) and those that intersect it at least once (s), together with the combined total escape efficiency. The fitted models are shown as functions of $^{239}$Pu source thickness for Si, Ti, Ta and U substrates, with the corresponding fitted parameters summarised in Table 2. The non-substrate-intersecting escape efficiencies are effectively coincident across all four substrates, whereas those of the substrate-intersecting cohort exhibit clear substrate-dependent differences, particularly at small and intermediate thicknesses. Consequently, the substrate dependence of the total escape efficiency arises predominantly from the substrate-intersecting cohort through the cohort-weighted combination of the two conditional efficiencies. This decomposition distinguishes recoil transport within the Pu layer from the additional effects associated with substrate interaction, without requiring an independent fit to the total escape efficiency. The corresponding $^{235m}$U recoil results for the Si substrate show qualitatively similar thickness dependence and are provided in the Supplementary Information (Figure S2 and Table S3).

The conditional non-substrate-intersecting escape efficiency fits (Figure 3(a) and Table 2) show effectively identical thickness dependence for Si, Ti, Ta and U substrates, with no statistically significant differences between the fitted parameters. This is consistent with the definition of this cohort: because these recoil ions never intersect the substrate, their escape behaviour is governed predominantly by transport within the Pu layer. Inverse-variance pooling of the four substrate-specific fits gives a thin-layer limiting efficiency ($\varepsilon_{\mathrm{ns}}$) of 99.99(13) %, a transport-shape exponent ($m_{\mathrm{ns}}$) of 1.21(1), a 50 % kernel escape depth ($R_{50}$) of 13.92(17) nm, and a longitudinal range-straggling parameter ($\sigma_R$) of 3.22(40) nm. The corresponding source thickness at which the fitted conditional efficiency reaches 50 % ($T_{50,\mathrm{ns}}$) is 24.69(21) nm, with an effective transition width ($\sigma_{\mathrm{T,ns}}$) of 24.1(4) nm. Cochran's Q tests detected no significant between-substrate heterogeneity in these fitted parameters, consistent with the common response observed in Figure 3(a). The observed thickness dependence reflects the competing effects of recoil energy loss and trajectory deflection during transport through the Pu layer. Electronic stopping progressively reduces recoil energy, while elastic nuclear collisions transfer energy and alter recoil direction, producing a distribution of projected ranges (Lindhard et al., 1963; Segrè, 1953). Together, these processes determine whether a recoil ion retains sufficient energy and a suitable trajectory to reach the exposed source surface. At $T \lesssim 10$ nm, the conditional escape efficiency remains close to unity because recoil ions within this cohort have relatively short distances to travel before reaching the exposed surface. Although isotropic recoil emission initially directs approximately half of the generated recoil ions towards the substrate, collisions within the Pu layer can redirect some of these ions before they reach the substrate. The conditional escape efficiency is therefore not limited to 50 %. As source thickness increases, a greater fraction of recoil ions is born at depths requiring longer transport distances to reach the exposed surface. These ions are progressively less likely to retain sufficient energy and a favourable trajectory to escape, resulting in a smooth decrease in the depth-averaged escape probability. The fitted range-survival model captures this behaviour, with a pooled residual standard deviation of 0.53(6) percentage points, a root-mean-square error (RMSE) of 0.52(5) percentage points, and a maximum deviation $< 1.2$ percentage points. The small residuals and absence of evident systematic structure indicate that the model provides a good description of the simulated non-substrate-intersecting escape efficiencies.

In contrast to the non-substrate-intersecting cohort, the substrate-intersecting conditional escape efficiency fits exhibit a pronounced dependence on substrate material, with the fitted curves remaining separated across the source-thickness range until no escape is possible (Figure 3(b)). The fitted thin-layer limiting efficiencies ($\varepsilon_{\mathrm{s}}$) are below unity and differ between substrates, at 77.4(4.6) %, 84.5(6.5) %, 93.8(6.6) % and 93.2(4.6) % for Si, Ti, Ta and U, respectively. The characteristic thickness scale ($L_{\mathrm{s}}$) increases from 8.27(60) nm for Si to 10.4(14) nm for Ta. Similarly, the thickness at which the conditional escape efficiency reaches 50 % ($T_{50,\mathrm{s}}$) increases from 4.46(28) nm for Si to 7.86(140) nm for Ta. These $T_{50,\mathrm{s}}$ values are substantially smaller than the corresponding 24.69(21) nm for the non-substrate-intersecting cohort, indicating that substrate-intersecting escape efficiency decreases over a narrower source-thickness range. The effective transition width of the substrate-intersecting efficiency ($\sigma_{\mathrm{T,\,s}}$) is comparatively consistent across the four substrates, with an inverse-variance weighted value of 5.67(14) nm. This is also substantially narrower than the 24.1(4) nm transition width obtained for the non-substrate-intersecting cohort. For the Si substrate, this quantity incorporates the lower source-thickness bound described in Section 2.2.2 because the fitted thin-layer limiting efficiency is below 84 %. The shape parameter ($m_{\mathrm{s}}$) does not differ significantly between substrates at the 95 % confidence level, although its fitted values range from 1.34(11) for Si to 1.68(55) for Ta. This trend may indicate a substrate contribution to the curvature of the thickness dependence, but the present simulations do not resolve such a difference conclusively. Fit residuals remain small across all substrates, with standard deviations of 0.22–0.64 percentage points, RMSE values of 0.21–0.62 percentage points, and maximum deviations $< 1.6$ percentage points. The absence of evident systematic residual structure indicates that the stretched-exponential model provides a good description of the simulated substrate-intersecting escape efficiencies.

The substantially more rapid decrease in the conditional escape efficiency of the substrate-intersecting cohort reflects the additional transport requirements for successful escape. For substrate-assisted escape, a recoil ion must first traverse part of the Pu layer to reach the substrate, undergo at least one substrate backscattering interaction, and then traverse the remaining Pu layer towards its exposed surface without being stopped. During both stages of transport through the Pu layer, the recoil ion loses energy through electronic stopping and energy transfer during elastic nuclear collisions, which also alter its trajectory (Lindhard et al., 1963). Increasing the source thickness therefore increases the transport distance both before and after substrate interaction. The recoil ion reaches the substrate with an energy and direction determined by its initial transport through the Pu layer; the subsequent substrate collision modifies both. Substrate-assisted escape is possible only when the recoil ion retains sufficient energy and favourable direction after substrate backscattering to traverse the entire Pu layer and reach the exposed surface. This behaviour contrasts with the non-substrate-intersecting cohort, whose thickness dependence is described by a depth-averaged range-survival response for recoil ions generated throughout the source layer. As the source becomes thicker, the fraction of recoil ions able to escape decreases progressively, but the contribution from ions born close to the exposed surface produces a gradual, asymptotic decline towards zero. For the substrate-intersecting cohort, recoil ions escaping following substrate backscattering must instead traverse the full source-layer thickness from the substrate interface to the exposed surface. Their escape probability consequently decreases much more rapidly with increasing thickness and eventually reaches zero as the required transport distance exceeds the range of the recoil ion. The fitted parameters therefore describe the combined response of substrate-collision kinematics and transport through the Pu layer. In the thin-layer limit, where losses during transport through Pu approach zero, the fitted limiting efficiency reflects the substrate-dependent probability that a recoil ion intersecting the substrate is redirected into an escaping trajectory. This remains an effective model parameter, rather than a direct measurement of the substrate backscattering probability in isolation.

The substrate dependence is consistent with the mass-ratio dependence of heavy-ion scattering from substrate atoms (Lindhard et al., 1963; Bøttiger et al., 1971). For a given recoil mass, the substrate influences the energy and momentum transferred during collisions, and therefore the angular distribution and residual energy of the recoil ions. The lighter Si substrate permits greater energy transfer, suppressing large-angle substrate backscattering and increasing absorption probabilities. In contrast, heavier Ta and U substrates favour recoil return with higher mean kinetic energy (Figure 4(b)). This combination increases the probability that a recoil can cross the remaining Pu layer. The resulting backscattering to absorption ratios per substrate intersection, weighted over source thickness, are 79.5(9):20.5(9) % for Si, 85.0(13):15.0(13) % for Ti, 91.0(17):9.0(17) % for U and 91.7(16):8.3(16) % for Ta. Since individual recoil ions can intersect the substrate multiple times, these intersection-level ratios differ from the ratios calculated for individual substrate-intersecting recoil ions. When each recoil ion is counted only once according to its ultimate substrate-absorption outcome, the ultimately backscattered to absorbed ratios by the substrate are 33.4(86):66.6(86) %, 44.6(129):55.4(129) %, 53.4(160):46.6(160) % and 54.7(157):45.3(157) %, for Si, Ti, U and Ta, respectively. The slightly lower return fraction for U than Ta may reflect differences in atomic screening and interatomic spacing.

Figure 3(c) shows the total $^{224}\mathrm{Ra}$ recoil escape efficiency, defined by Eq. (1f) and fitted using the cohort-weighted combination of the fitted conditional escape efficiencies shown in Figures 3(a) and 3(b), according to Eq. (4). Substrate-dependent differences are most pronounced at small and intermediate source thicknesses, with an overall ordering of $\mathrm{Si} < \mathrm{Ti} < \mathrm{U} \approx \mathrm{Ta}$, before the curves converge at $T \approx 15$ nm to a common, gradually declining tail. The combined model reproduces the simulated total efficiencies well, with an RMSE of 0.47(5) percentage points and a maximum deviation $< 0.95$ percentage points. This supports the cohort-weighted approach without requiring an additional independent fit to the total escape efficiency.

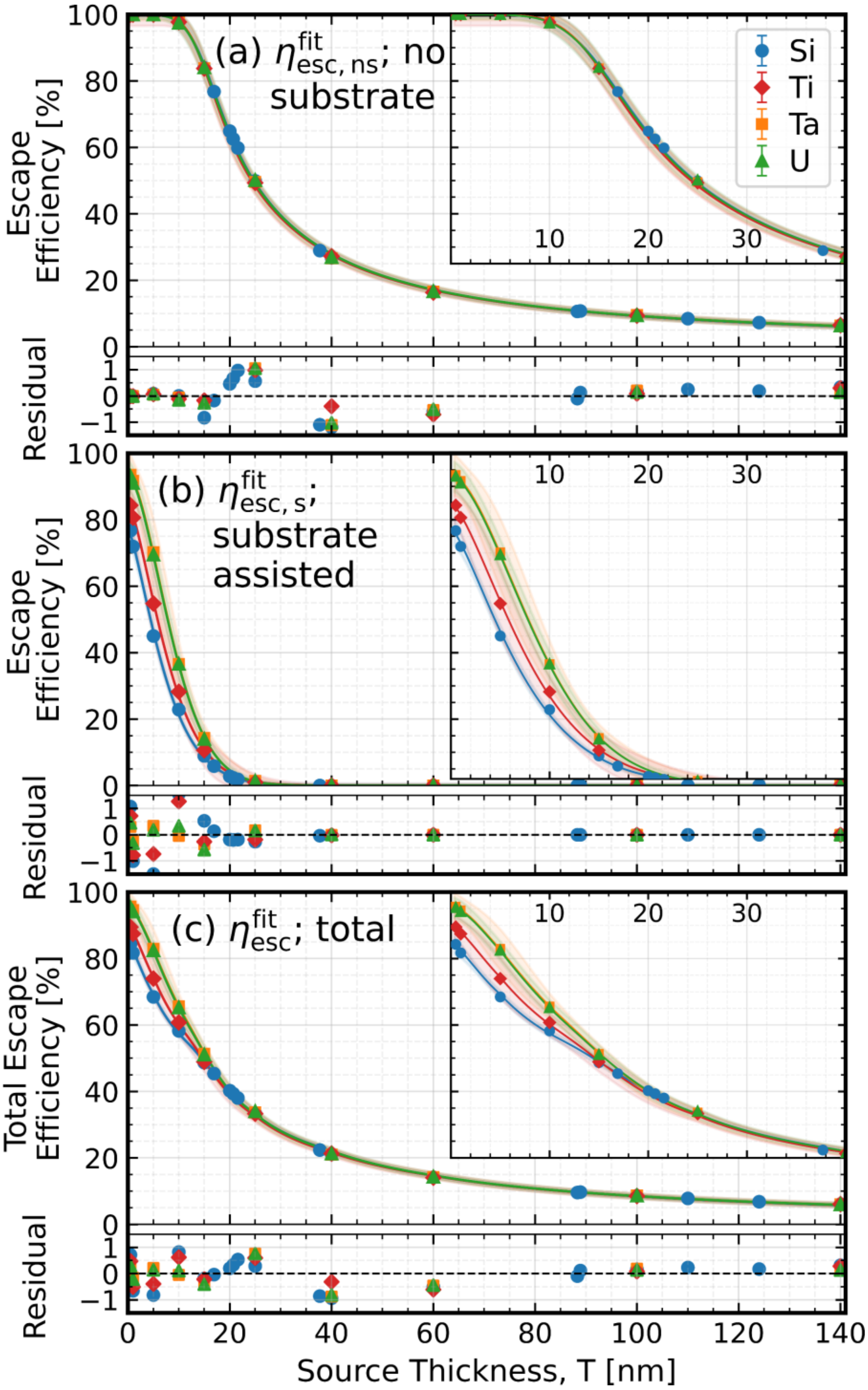

**Figure 3:** Simulated $^{224}Ra$ recoil escape efficiencies as a function of $^{239}Pu$ source thickness for Si, Ti, Ta, and U substrates, with corresponding fitted models. (a) Conditional escape efficiency for recoil ions that never intersect the substrate. (b) Conditional escape efficiency for recoil ions that intersect the substrate at least once. (c) Total escape efficiency. Insets expand the $T = 0 – 40$ nm region, with the y axis scaled

to the main plot. Residuals show deviations between simulated points and fitted models; the $\pm 1\sigma$ predictive uncertainty bands combine propagated parameter uncertainty and residual scatter in quadrature. Legend applies to all plots.

**Table 2:** Fitted parameters and derived characteristic source-thickness quantities for the non-substrate-intersecting and substrate-intersecting escape efficiency models applied to the corresponding simulated $^{224}$Ra recoil-ion cohorts as a function of $^{239}$Pu source thickness for Si, Ti, Ta, and U substrates. For both models, $\varepsilon$ denotes the thin-layer limiting efficiency, $m$ is the dimensionless transport-shape exponent, $T_{50}$ is the 50 % escape efficiency thickness, and $\sigma_{\mathrm{T}}$ is the effective transition width, with subscripts ‘ns’ and ‘s’ identifying the respective cohorts. For the non-substrate-intersecting model, $R_{50}$ is the 50 % kernel escape depth and $\sigma_{\mathrm{R}}$ is the effective longitudinal range-straggling parameter. For the substrate-intersecting model, $L_{\mathrm{s}}$ is the characteristic thickness scale. The two conditional components are combined to model the total recoil escape efficiency.

| Model | Parameter | Substrate | | | |
| --- | --- | --- | --- | --- | --- |
| | | Si | Ti | Ta | U |
| Non-substrate-intersecting | $\varepsilon_{\mathrm{ns}}$ [%] | 99.99(13) | 99.99(404) | 100(3) | 100(3) |
| | $R_{50}$ [nm] | 14.0(2) | 13.6(11) | 13.6(9) | 13.8(8) |
| | $\sigma_{\mathrm{R}}$ [nm] | 3.32(56) | 3.07(102) | 3.05(91) | 3.30(112) |
| | $m_{\mathrm{ns}}$ [a.u.] | 1.21(1) | 1.19(5) | 1.19(5) | 1.12(6) |
| | $T_{50,\,\mathrm{ns}}$ [nm] | 24.7(2) | 24.3(10) | 24.4(9) | 24.6(9) |
| | $\sigma_{\mathrm{T},\,\mathrm{ns}}$ [nm] | 24.1(4) | 24.1(16) | 24.2(14) | 24.3(16) |
| Substrate-intersecting | $\varepsilon_{\mathrm{s}}$ [%] | 77.4(46) | 84.5(65) | 93.8(66) | 93.2(46) |
| | $L_{\mathrm{s}}$ [nm] | 8.27(60) | 9.08(153) | 10.4(14) | 10.4(73) |
| | $m_{\mathrm{s}}$ [a.u.] | 1.34(11) | 1.43(52) | 1.68(55) | 1.67(16) |
| | $T_{50,\,\mathrm{s}}$ [nm] | 4.46(28) | 5.83(150) | 7.86(140) | 7.80(71) |
| | $\sigma_{\mathrm{T},\,\mathrm{s}}$ [nm] | 5.63(15) | 6.29(120) | 5.90(97) | 5.93(47) |

The mean kinetic energy of escaping $^{224}$Ra recoil ions (Figure 4(a)) decreases rapidly with source thickness before approaching a common plateau. The substrate ordering changes from Si $<$ Ti $<$ U $\approx$ Ta at very small thicknesses to Si $>$ Ti $>$ U $\approx$ Ta above $T \sim 3$ nm. This reversal is consistent with changing contributions from the two recoil-ion cohorts rather than a change in substrate-scattering behaviour: at small thicknesses, substrate-intersecting recoil ions contribute substantially to the escaping population, whereas their contribution decreases rapidly with increasing thickness. The mean energy following successful substrate backscattering (Figure 4(b)) consistently follows Si $<$ Ti $<$ U $\approx$ Ta. Thus, recoil ions returned by the heavier substrates retain higher mean energies, which may favour their subsequent escape through the Pu layer and influence their retention within the collection assembly (Section 3.1.3).

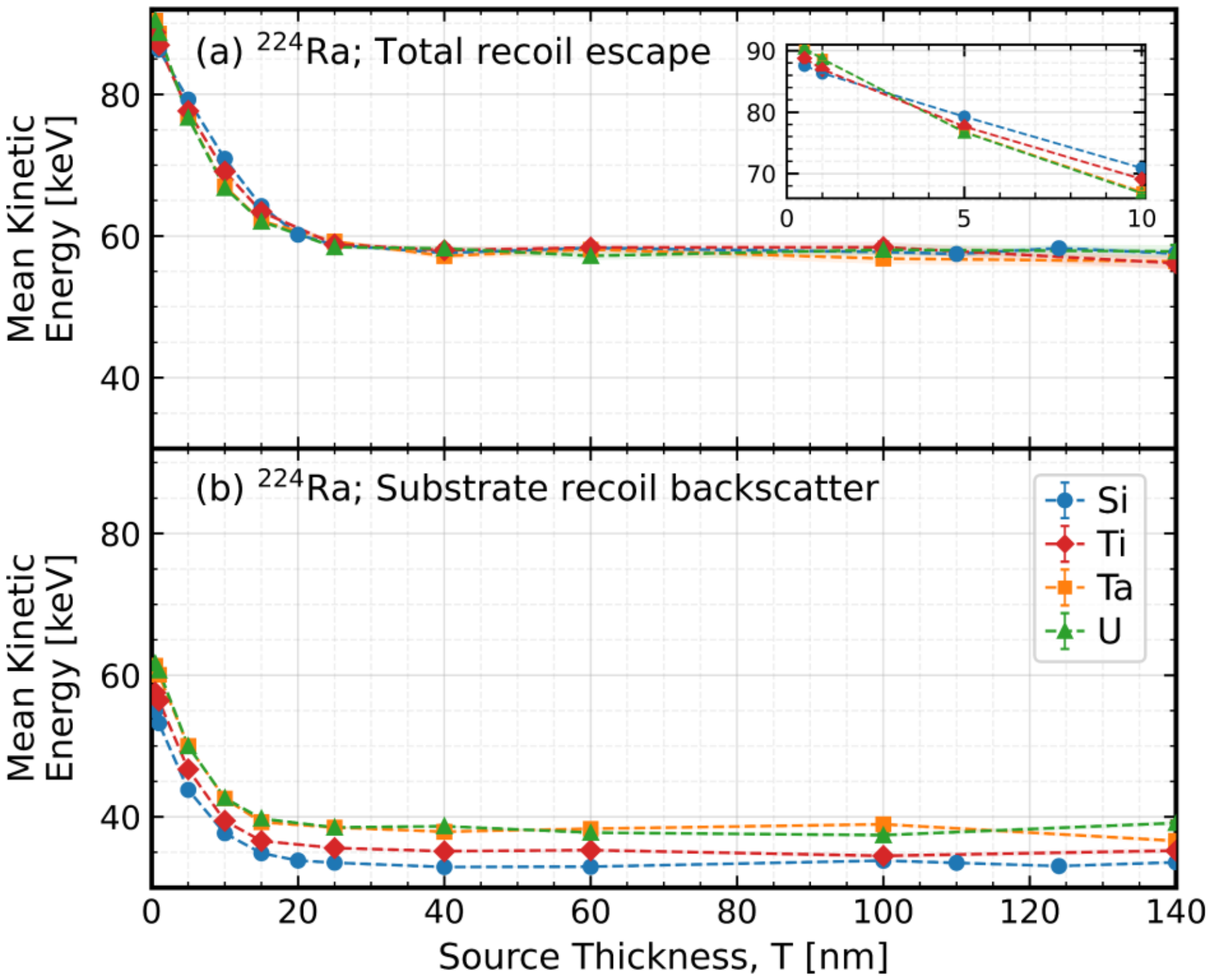

**Figure 4:** Mean simulated $^{224}$Ra recoil-ion kinetic energy as a function of $^{239}$Pu source thickness for Si, Ti, Ta, and U substrates. (a) Mean recoil kinetic energy at source escape for all recoil ions that successfully escaped the source layer; the inset expands the $T \leq 10$ nm region to highlight substrate differences. (b) Mean recoil kinetic energy at exit from the substrate following successful backscattering. The latter is an event-level distribution, so a recoil ion may contribute more than once if it undergoes multiple substrate backscattering events. Energies were binned in 1 keV intervals. Points show simulated means with ±1 standard error of the mean (SEM); dashed lines connect substrate-specific values, and shaded bands represent the corresponding uncertainty between simulated thickness points. Legend applies to all plots.

For all escaping recoil ions, the angular distribution is broadly stable at moderate and large source thicknesses, although a measurable centroid shift occurs in the ultrathin regime (Figure 5(a)). For the Si substrate, the mean escape angle decreases from 47.2(1)° at 0.5 nm to 45.5(1)° at 1 nm, approaching a plateau of 41.4(1)° at $T \gtrsim 10$ nm. Within the total escaping population, the substrate-intersecting recoil ions exhibit a narrower escape-angle distribution with a smaller mean escape angle. For this cohort, the mean escape angle for Si decreases from 43.8(1)° at 0.5 nm to 42.3(1)° at 1 nm, approaching a plateau of 37.4(11)° at $T \gtrsim 10$ nm. In contrast, the angular distribution immediately after successful substrate backscattering shows no statistically significant thickness-dependent centroid shift (Figure 5(b)). This suggests that the thickness-dependent angular change observed at final escape arises predominantly during subsequent transport through the Pu layer.

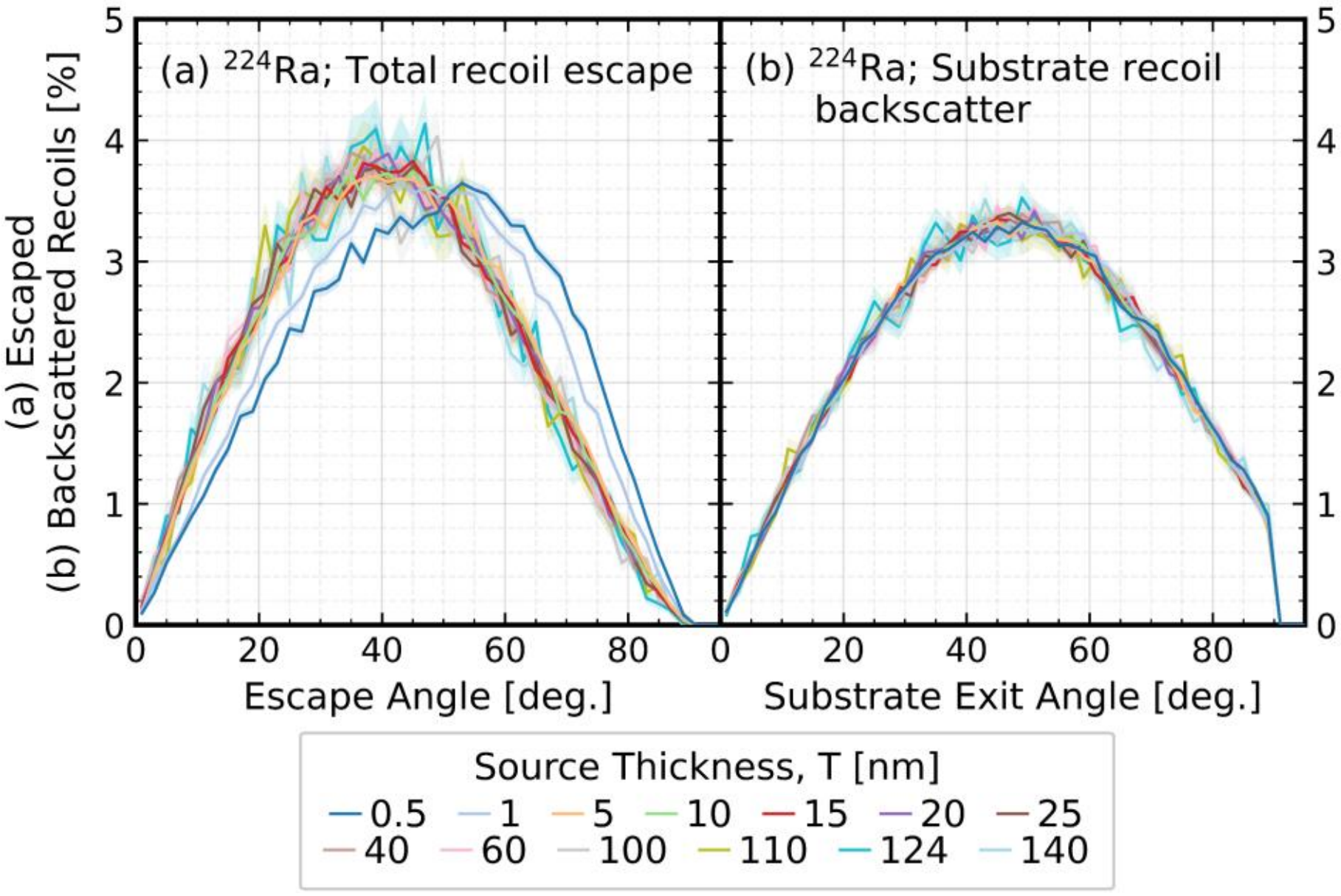

**Figure 5:** Simulated $^{224}$Ra recoil-ion angular distributions as a function of $^{239}$Pu source thickness on a Si substrate. (a) Angular distribution of all recoil ions that successfully escape the Pu layer. (b) Angular distribution of recoil ions at substrate exit following successful substrate backscattering. The comparison suggests that thickness-dependent changes in the final escape angle arise predominantly during subsequent transport through the Pu layer. Shaded bands represent Wilson confidence intervals for the fraction of events in each 2° angular bin. 0° is directed towards the collection assembly, 90° is parallel to the source surface, and 180° is directed towards the substrate.

Overall, the escape results show that the non-substrate-intersecting cohort is described by a common range-survival response of the Pu layer, whereas substrate-intersecting escape is controlled by the coupled effects of substrate backscattering and transport within the Pu layer. The close agreement of the fitted models with the simulated data indicates that the fitted parameters provide a compact description of the simulated transport without assigning microscopic meaning where the model is empirical.

### *3.1.3. Recoil-ion transmission and retention efficiency modelling*

Figure 6 shows the fitted $^{224}$Ra recoil transmission and retention efficiencies as functions of $^{239}$Pu source thickness for Si, Ti, Ta and U substrates; the fitted parameters are summarised in Table 3. Transmission is conditional on escape from the source, whereas retention is conditional on at least one intersection (at least one transmitted hit) with the collection assembly, as schematically shown in Figure 2. Transmission is governed primarily by the source–collection assembly geometry and the trajectories of escaping recoil ions, while retention depends on the interactions of recoil ions with the collection assembly and their trajectories at assembly entry. The corresponding $^{235m}U$ results for the Si substrate show the same qualitative thickness dependence and are provided in the Supplementary Information (Figure S3 and Table S4).

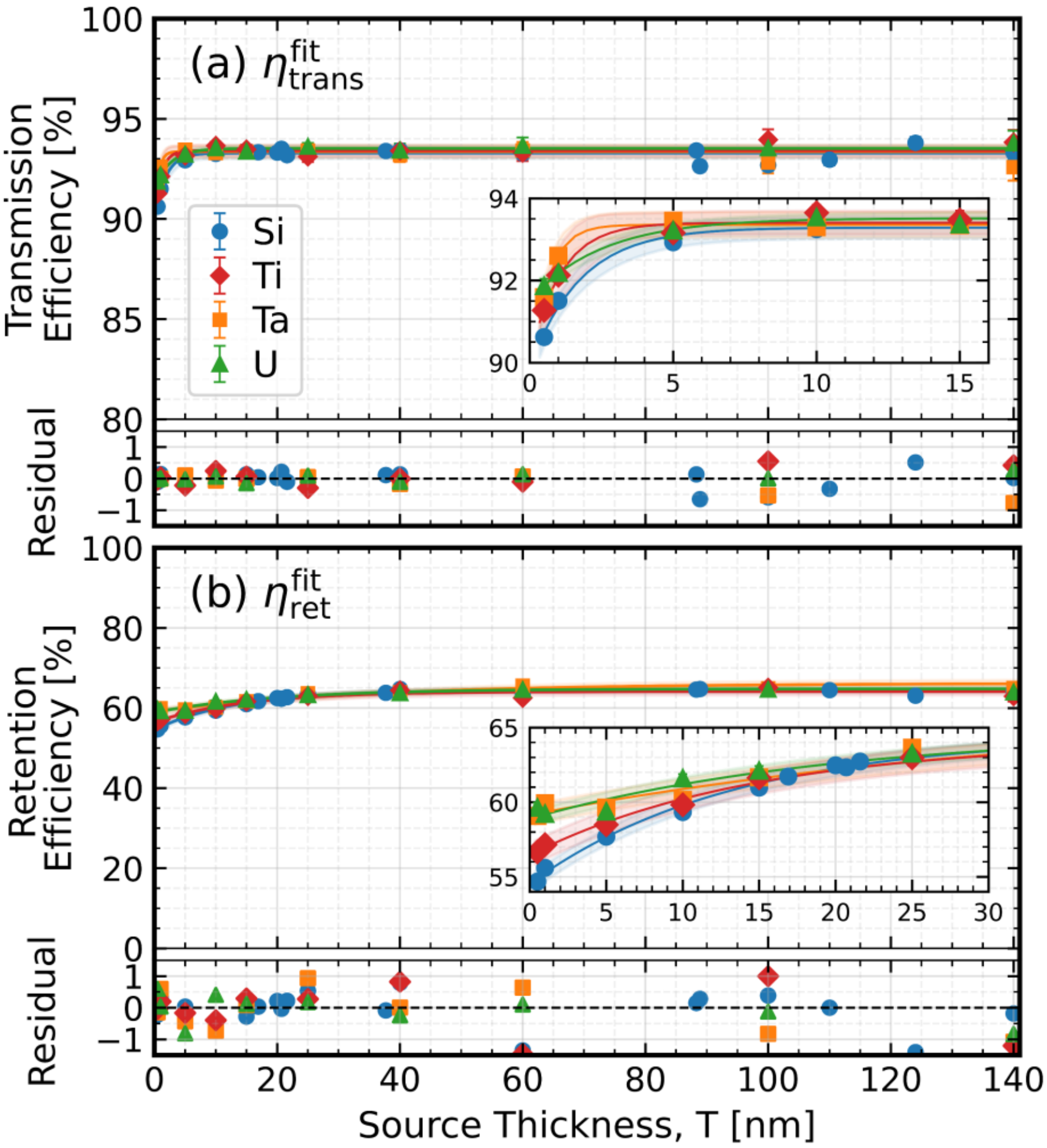

**Figure 6:** Simulated $^{224}Ra$ recoil transmission and retention efficiencies as functions of $^{239}Pu$ source thickness for Si, Ti, Ta, and U substrates, with corresponding fitted models. (a) Conditional transmission efficiency. (b) Conditional retention efficiency. Insets expand the small source-thickness region to show substrate dependence. Residuals show deviations between simulated points and fitted models; the $\pm 1\sigma$ predictive uncertainty bands combine propagated parameter uncertainty and residual scatter in quadrature. Legend applies to all plots.

**Table 3:** Fitted parameters for the transmission and retention efficiency models applied to the corresponding simulated $^{224}Ra$ recoil-ion cohorts as a function of $^{239}Pu$ source thickness for Si, Ti, Ta, and U substrates. Transmission is conditional on source escape, and retention is conditional on at least one collection-assembly intersection. For transmission, $t_0$ and $t_\infty$ denote the thin-layer limiting and saturation efficiencies, respectively, while $L_\mathrm{t}$ is the characteristic thickness scale of the transition. For retention, $r_0$, $r_\infty$, and $L_\mathrm{r}$ denote the corresponding quantities.

| Model | Parameter | Substrate | | | |
| --- | --- | --- | --- | --- | --- |
| | | Si | Ti | Ta | U |
| Transmission | $t_0$ [%] | 89.9(5) | 90.6(10) | 89.2(11) | 91.5(3) |
| | $t_\infty$ [%] | 93.3(1) | 93.4(1) | 93.4(1) | 93.5(1) |
| | $L_\mathrm{t}$ [nm] | 1.77(46) | 1.08(80) | 0.59(16) | 2.54(84) |
| Retention | $r_0$ [%] | 54.5(1) | 56.5(3) | 59.1(2) | 58.9(2) |
| | $r_\infty$ [%] | 64.5(2) | 64.1(5) | 66.2(8) | 64.8(5) |
| | $L_\mathrm{r}$ [nm] | 13.2(6) | 14.8(24) | 35.1(66) | 20.1(35) |

The simulated transmission efficiency (Figure 6(a)) increases by only a few percentage points from its thin-layer limit before approaching a plateau by $T \approx 10$ nm, consistent with the stabilisation of the escape-angle distribution over the same thickness range (Figure 5(a)). The fitted saturation efficiencies ($t_\infty$) are statistically consistent across substrates, giving an inverse-variance weighted value of 93.4(1) %, with no significant heterogeneity between substrates. The fitted thin-layer limiting efficiencies ($t_0$) range from 89.2(11) % for Ta to 91.5(3) % for U, with Si and Ti intermediate, corresponding to a reduction of ~ 2–4 percentage points relative to $t_\infty$. The characteristic thickness scales ($L_t$) range from 0.59(16) nm for Ta to 2.54(84) nm for U, with Si and Ti intermediate. The model reproduces the simulated efficiencies well, with a pooled residual standard deviation of 0.24(3) percentage points, an RMSE of 0.25(3) percentage points and a maximum deviation < 0.8 percentage points, with no systematic structure in the residuals. Overall, once the escape-angle distribution has stabilised, transmission is largely insensitive to substrate material and reaches its limiting value rapidly with increasing source thickness. The transmitted recoil energy distributions at collection-assembly entry closely follow the corresponding escape distributions, consistent with no energy loss in vacuum.

Retention efficiency increases more gradually with source thickness than transmission efficiency (Figure 6(b)). The fitted thin-layer limiting efficiencies ($r_0$) show a clear substrate dependence, with values of 54.5(1) %, 56.5(3) %, 58.9(2) % and 59.1(2) % for Si, Ti, U and Ta substrates, respectively. The Ta and U values are statistically indistinguishable, whereas Si and Ta differ by 4.6 percentage points, giving an overall substrate ordering of $\mathrm{Si} < \mathrm{Ti} < \mathrm{U} \approx \mathrm{Ta}$. In contrast, the fitted saturation efficiencies ($r_{\infty}$) are consistent with a common limiting value; inverse-variance weighting gives 64.6(2) %, with no significant heterogeneity between substrates. The characteristic retention thickness scale ($L_r$) varies more substantially, with 13.2(6) nm, 14.8(24) nm, 20.1(35) nm and 35.1(66) nm for Si, Ti, U and Ta substrates, respectively. This indicates that the rate at which retention approaches its limiting value depends on substrate material, with a more gradual increase for the heavier Ta and U substrates. The fitted models reproduce the simulated retention efficiencies without evident systematic bias, with residual standard deviations of 0.47–0.79 percentage points, RMSE values of 0.45–0.75 percentage points, and maximum deviations < 1.47 percentage points. The greater residual scatter here compared with escape and transmission is consistent with retention being conditioned on the transmitted population, which represents the smallest trial population in the sequential efficiency calculations.

The $^{224}\mathrm{Ra}$ recoil retention behaviour is closely linked to the energy distribution of recoil ions entering the collection assembly. Figure 7 shows the mean entry energy of recoil ions that were ultimately retained. This decreases from ~ 60–65 keV at the smallest source thicknesses to ~ 34–36 keV at ~ 25–40 nm, beyond which it changes little. The substrate ordering follows that observed for the mean energy of escaping recoil ions (Figure 4(a)), changing from $\mathrm{Si} < \mathrm{Ti} < \mathrm{U} \approx \mathrm{Ta}$ to $\mathrm{Si} > \mathrm{Ti} > \mathrm{U} \approx \mathrm{Ta}$ at $T \approx 3$ nm, then gradually converging. This reversal is consistent with the changing contributions of the substrate-intersecting and non-substrate-intersecting cohorts to the escaping population. The evolving energy distribution therefore provides an explanation for the more gradual thickness dependence of retention compared with transmission. The simulated retention probability also depends on the energy and angle at which recoil ions enter the collection assembly, as shown in Figure S4 of the Supplementary Information. Retention probability increases sharply for entry energies below ~ 3 keV across a broad range of angles. The angular distributions of ultimately retained recoil ions (Figure 8) stabilise by $T \approx 10$ nm, similar to the escape distributions, while a persistent population at entry angles above 90° is consistent with recoil backscattering from the assembly and subsequent re-intersection. Following backscattering from the collection assembly (where the recoil ion hits the collection assembly and is transmitted but not retained), the recoil ion may intersect the assembly again along the modified trajectory. This process may occur multiple times before the recoil ion is ultimately retained, as illustrated schematically in Figure 2. These results indicate that retention depends not only on the initial assembly intersection, but also on the possibility of multiple interactions before implantation. For the Si substrate, ultimately retained recoil ions underwent an average of $\sim 2.5$ collection-assembly intersections (transmitted hits, or backscattering events) before retention occurred. If retention were governed solely by the evolving angular distribution, it would be expected to approach saturation on a similar thickness scale to transmission. The broader thickness scale reflects the evolution of the energy distribution of escaping, and consequently transmitted, recoil ions with increasing source thickness.

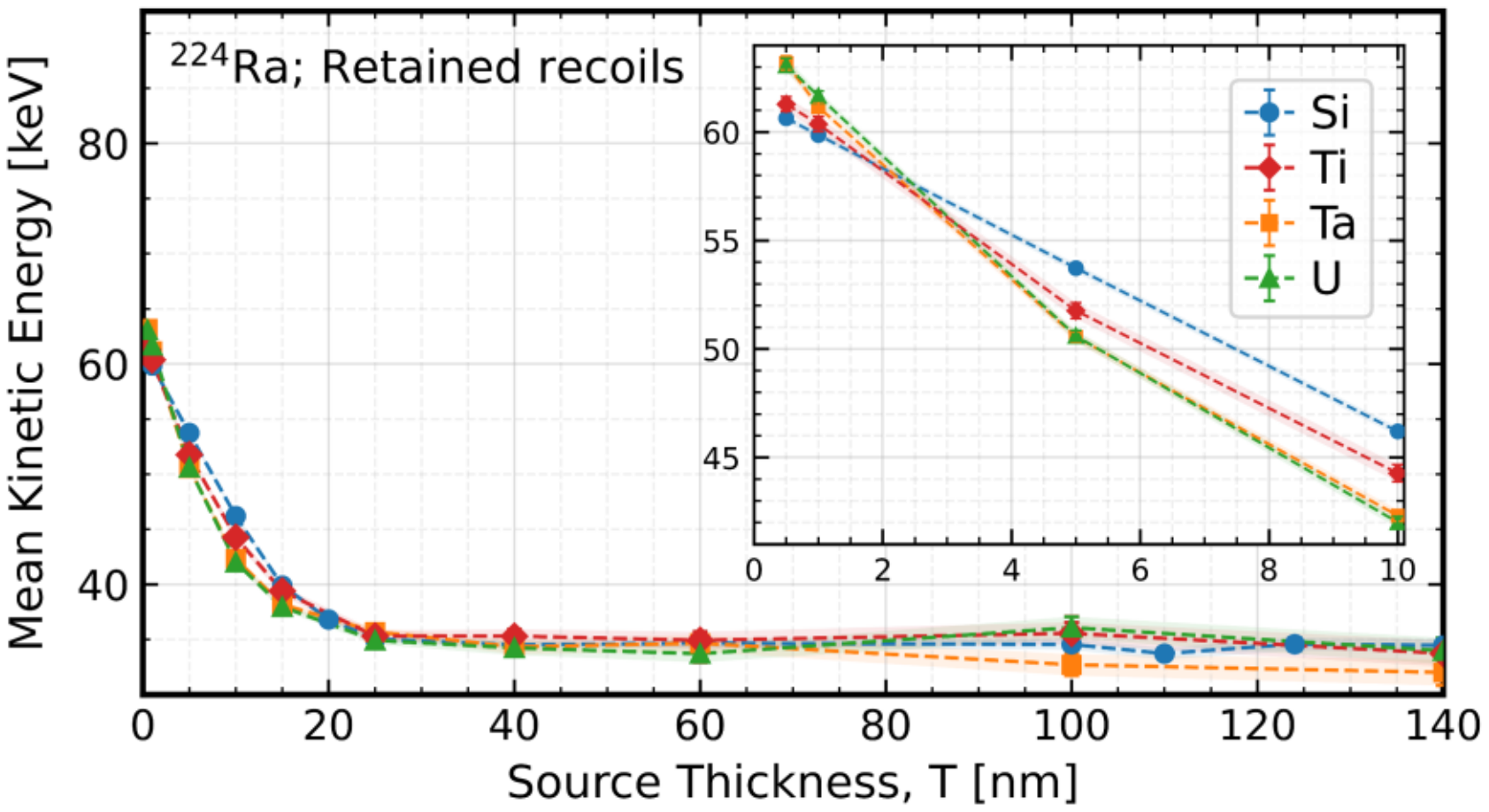

**Figure 7:** Mean simulated kinetic energy at collection-assembly entry of $^{224}Ra$ recoil ions ultimately retained within the collection assembly, as a function of $^{239}Pu$ source thickness for Si, Ti, Ta, and U substrates. The inset expands the $T \leq 10$ nm region to highlight substrate differences. Energies were binned in 1 keV intervals. Points show the simulated means with $\pm 1$ SEM; dashed lines connect substrate-specific values, and shaded bands represent the corresponding uncertainty between simulated thickness points.

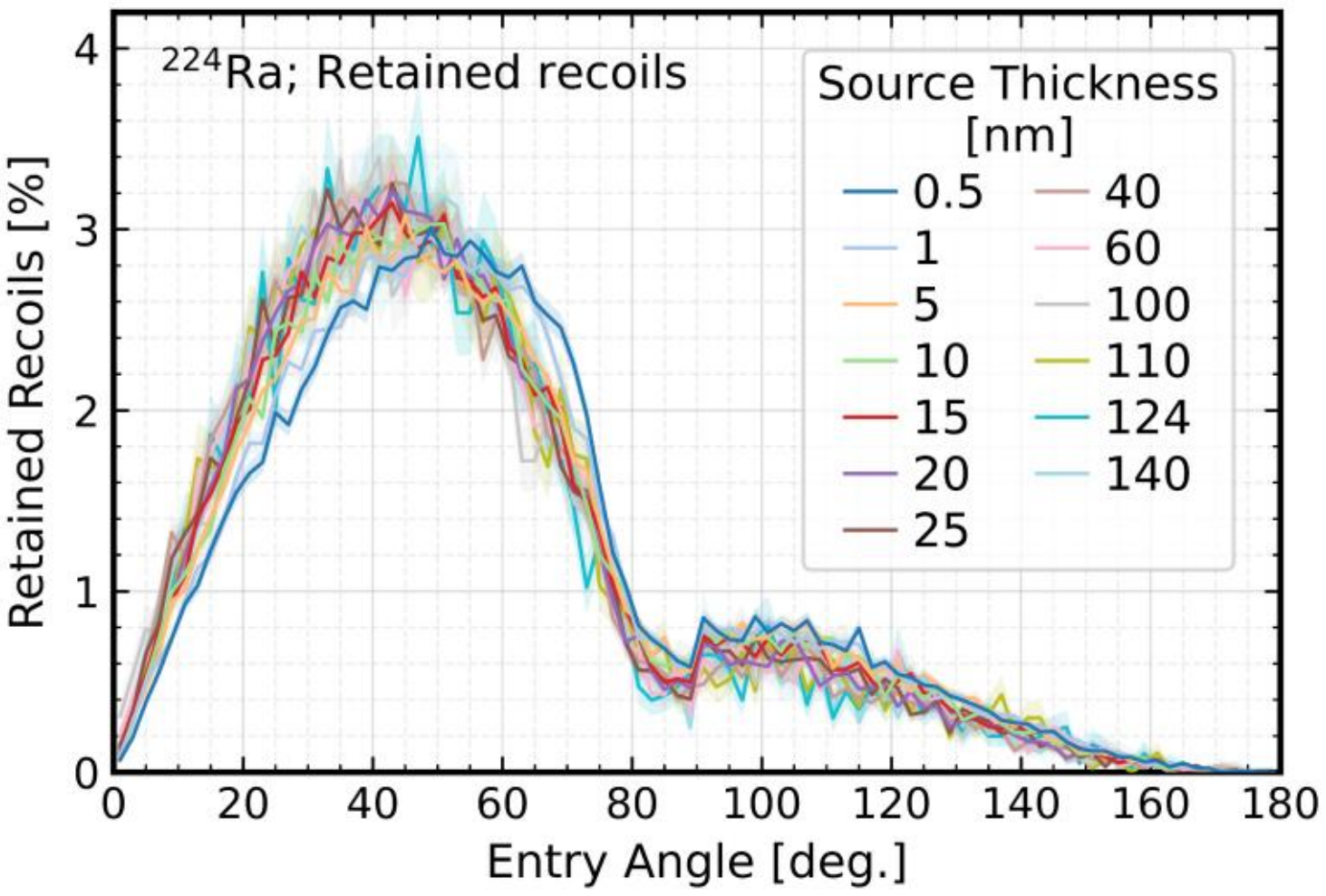

**Figure 8:** Simulated $^{224}Ra$ recoil-ion angular distributions at collection-assembly

intersection for recoil ions ultimately retained in the collection assembly, as a function of $^{239}$Pu source thickness on a Si substrate. Shaded bands represent Wilson confidence intervals for the fraction of events in each 2° angular bin. 0° is directed towards the collection assembly, 90° is parallel to the source surface, and 180° is directed towards the substrate.

Retention depends on the energy and direction of recoil ions at collection-assembly intersection, together with the assembly materials. The mass ratio between the assembly material and the recoil ion influences energy and momentum transfer during collisions, affecting whether a recoil ion is backscattered (transmitted only) or implanted (retained) (Bøttiger et al., 1971). Since the collection assembly contains multiple materials and permits repeated intersections, both its material composition and geometry influence the probability of eventual retention.

The mean projected implantation depth of retained $^{224}$Ra recoil ions decreased with increasing source thickness, approaching saturation over the source-thickness range of approximately 20–30 nm. Over all substrates, the saturated mean implantation depth was approximately 10.3 nm, with corresponding values of 5.6, 6.6, 8.5 and 21.7 nm in the steel, Ti, Al and plastic components, respectively. The relative implantation populations within each collection assembly component also varied with source thickness, with an increasing fraction of retained recoil ions becoming implanted in the Ti foil. In the saturation regime, approximately 50.2 %, 28.6 %, 20.7 % and 0.5 % of retained recoil ions were implanted in the Ti, Al, plastic and steel components, respectively, with no statistically significant substrate dependence observed in either the saturated mean implantation depths or the relative implantation populations. Comparable material- and thickness-dependent implantation behaviour, its physical interpretation and its implications for IC-electron detection are discussed for $^{235m}$U recoil ions in Reed et al. (2026b).

Overall, transmission and retention exhibit different thickness dependences. Transmission rapidly approaches a common, geometry-limited value as the escape-angle distribution stabilises, whereas retention increases more gradually as source thickness changes the energy distribution of recoil ions reaching the collection assembly. Substrate effects are consequently small for transmission but remain evident in the thin-layer retention limit and the rate of approach to saturation. Collection-assembly geometry also influences both efficiencies by determining the range of recoil trajectories that can intersect the assembly and the possibility of repeated intersections before retention. These results demonstrate that transmission and retention represent distinct stages of post-escape transport and must be considered separately when determining total collection efficiency.

### *3.1.4. Recoil-ion total collection efficiency modelling*

The total collection efficiency was calculated as the product of the modelled escape, transmission and retention efficiencies using Eq. (7), following the sequential conditional-probability definition in Eq. (1i). This factorisation does not assume statistical independence between the stages and introduces no additional fit parameters. Figure 9 shows that the combined model reproduces the simulated total $^{224}\text{Ra}$ recoil collection efficiencies across the source-thickness range. Substrate-dependent differences are most pronounced at small source thicknesses, with the efficiencies ordered $\text{Si} < \text{Ti} < \text{U} \approx \text{Ta}$, before converging by ~ 20 nm. The model reproduces the simulated results with residual standard deviations of 0.28–0.42 percentage points, RMSE values of 0.27–0.40 percentage points, and maximum deviations < 0.75 percentage points. The total $^{235m}\text{U}$ recoil collection efficiency results for the Si substrate show a qualitatively similar thickness dependence and are provided in Figure S5 of the Supplementary Information.

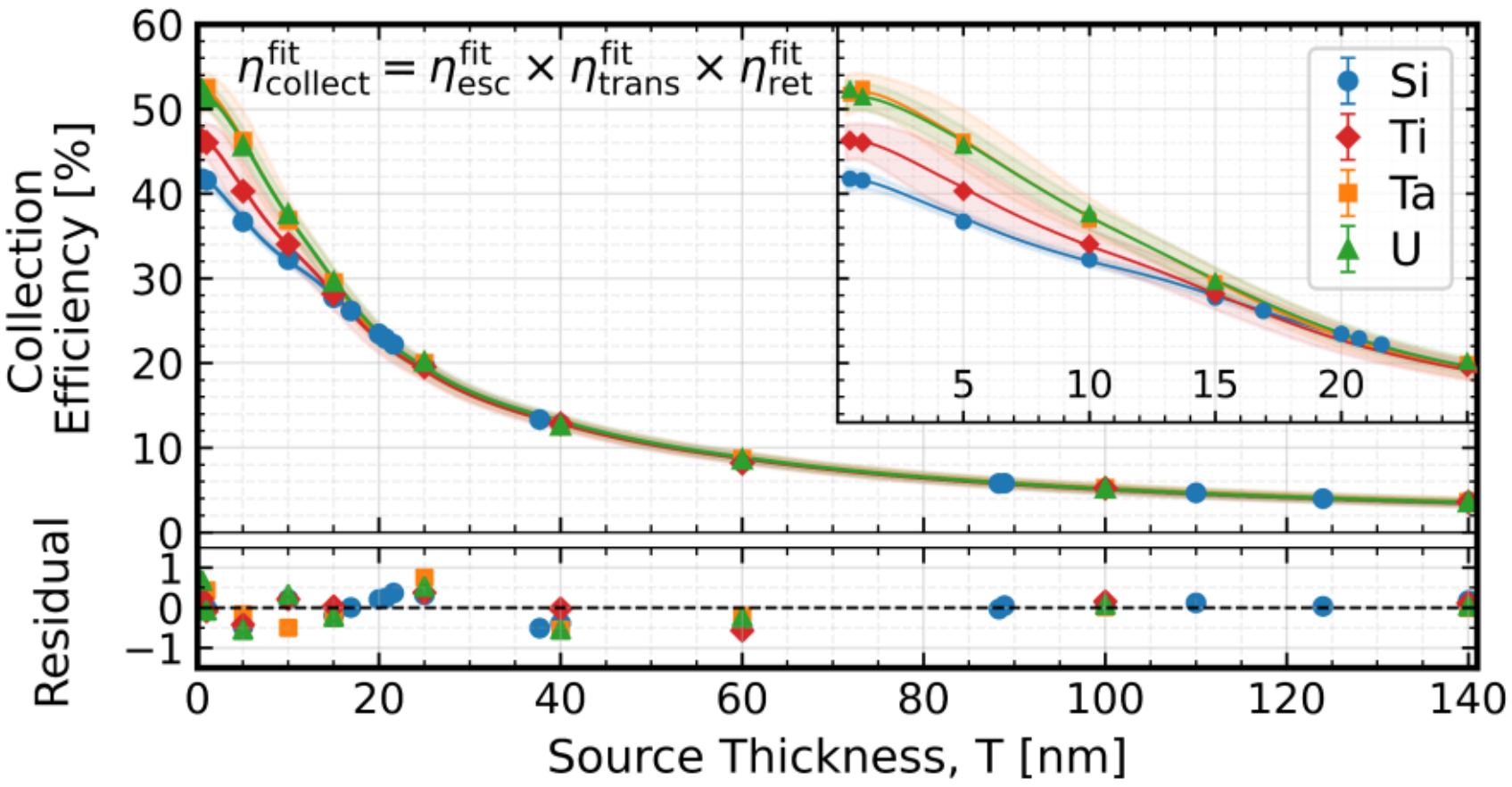

**Figure 9:** Simulated total $^{224}\text{Ra}$ recoil collection efficiency as a function of $^{239}\text{Pu}$ source thickness for Si, Ti, Ta, and U substrates, with fitted models. Total collection efficiency is modelled as the product of the fitted escape, transmission, and retention efficiencies. The inset expands the $T = 0 – 25$ nm region, with the y axis scaled to the main plot. Residuals show deviations between simulated points and the fitted model; the $\pm 1\sigma$ predictive uncertainty bands combine propagated component-parameter uncertainty and residual scatter in quadrature.

The total collection-efficiency trends follow directly from the individual components. At small source thicknesses, substrate dependence arises predominantly through substrate-assisted escape, with a secondary contribution from substrate-dependent retention. As thickness increases, the decreasing escape efficiency becomes the dominant factor reducing total collection. The convergence of the total collection curves therefore does not indicate that the individual efficiency components become identical; rather, the substrate-sensitive contributions become less influential as escape probability decreases and transmission and retention approach their respective limiting values. The agreement of Eq. (7) with the simulated results indicates that the individual conditional efficiency components can be modelled separately and effectively combined to produce an accurate continuous description of total collection efficiency.

## *3.2. Experimental recoil-ion collection determination results*

### *3.2.1. Experimental $^{224}Ra$ recoil collection efficiency and $^{239}Pu$ self-sputtering yield*

Figure 10 shows the α-particle spectra measured from the collection assemblies following $^{224}Ra$ collection from the seven $^{228}Th$-spiked $^{239}Pu$ recoil-ion sources. When normalised for collection time, thinner sources gave stronger recoil α-lines, reflecting the increased probability of recoil escape. The α-lines of the $^{224}Ra$ daughter nuclide and its subsequent decay-chain nuclides are clearly resolved. $^{239}Pu$ is also observed in the spectra from the three thickest sources, consistent with self-sputtering. No detectable $^{235}U$ recoil daughter activity at the characteristic α-energies of 4365 and 4396 keV was observed, consistent with its long half-life and illustrating why direct α-spectrometric determination of $^{235m}U$ recoil collection efficiency is impractical (Singh et al., 2022). The fitted peak information and corresponding literature values are summarised in Table 4. Generally, all measured intensities and peak energies were consistent with literature values within uncertainty. For $^{239}Pu$, the approximately 7 keV lower fitted peak energy for $^{239}Pu$ relative to the intensity-weighted reference energy may reflect the unresolved α-line structure and asymmetric peak tailing.

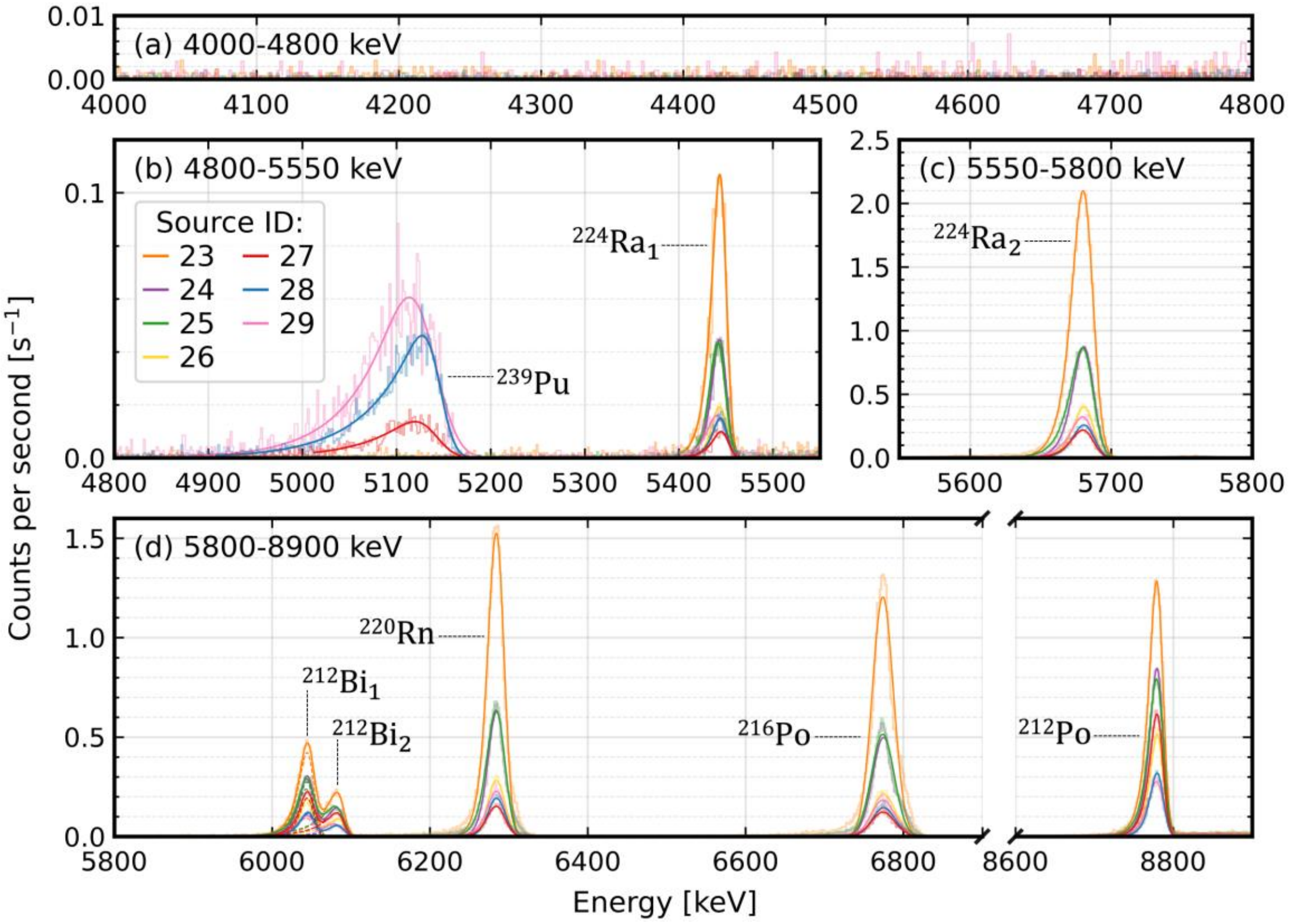

**Figure 10:** Alpha-particle spectra measured from collection assemblies following collection from $^{228}Th$-spiked $^{239}Pu$ recoil-ion sources on Si substrates. Histograms show measured spectra with an energy bin width of 1.7 keV, bold solid lines show total peak fits, and dashed lines show individual fitted peak components. Source identifiers correspond to Table 1, with source thickness increasing with identifier. (a) The $^{235}U$ region, demonstrating the absence of detectable $^{239}Pu$ daughter recoil activity. (b) The unresolved α-lines of self-sputtered $^{239}Pu$ and the lower-energy $^{224}Ra$ α-line. (c) The higher-energy $^{224}Ra$ α-line. (d) α-lines of subsequent $^{224}Ra$ decay-chain nuclides. Legend applies to all plots.

**Table 4:** Representative α-spectra peak fit information for collected recoil products from the seven $^{228}$Th-spiked $^{239}$Pu recoil-ion sources shown in Figure 10. Experimental peak energies, FWHM values and intensities are compared with reference energies and emission intensities from literature.

| Nuclide | Experimental peak energy [keV] | Reference peak energy [keV] | FWHM [keV] | Experimental intensity [%] | Reference intensity [%] | Reference |
|---|---|---|---|---|---|---|
| $^{239}Pu$ | 5140.1(24) | 5147.42(13) [a] | 38.6(53) | - | 99.82(21) [a] | (Browne and Tuli, 2014) |
| $^{224}Ra_1$ | 5448.5(4) | 5448.6(12) | 14.2(6) | 5.17(13) | 5.06(5) | (Chen et al., 2026) |
| $^{224}Ra_2$ | 5685.3(1) | 5685.37(15) | 13.8(2) | 94.8(13) | 94.92(5) | (Chen et al., 2026) |
| $^{212}Bi_1$ | 6050.3(2) | 6050.78(3) | 15.8(3) | - | 25.13(7) | (Martin, 2007) |
| $^{212}Bi_2$ | 6090.2(4) | 6089.88(3) | 14.4(9) | - | 9.75(5) | (Martin, 2007) |
| $^{220}Rn$ | 6288.3(8) | 6288.08(10) | 23.5(5) | - | 99.886(17) | (Wu, 2007) |
| $^{216}Po$ | 6774.9(2) | 6778.3(5) | 33.7(4) | - | 99.9981(3) | (Auranen and McCutchan, 2020) |
| $^{212}Po$ | 8784.8(1) | 8784.86(12) | 15.2(3) | - | 100 | (Martin, 2007) |

[a] The reference peak energy is the intensity-weighted mean of the three dominant $^{239}$Pu α-line energies, 5105.5(8) keV, 5144.3(8) keV and 5156.59(14) keV, with corresponding intensities of 11.94(7) %, 17.11(14) % and 70.77(14) %, respectively. The reference intensity is the sum of these individual intensities. Since the three α-lines could not be resolved experimentally, the weighted mean provides an indicative reference energy for comparison with the fitted peak position.

The measured $^{224}$Ra recoil activities enabled determination of the experimental total collection efficiencies for all seven sources (Table 5), as described in Section 2.3.1. The efficiencies decrease overall with increasing source thickness, from 33.3(43) % at 6.4(9) nm to approximately 4–5 % for the three thickest sources (100–149 nm). Repeat collections were consistent within their uncertainties. Four independent collections from source 26 gave a standard deviation of 0.52 percentage points, smaller than the individual measurement uncertainties of 1.9–2.7 percentage points (reduced $\chi^2 = 0.04$). Two independent measurements from source 24, 18.4(24) % and 19.6(35) %, were also consistent and gave a weighted mean of 18.8(20) %. Although source 24 exhibits a lower measured collection efficiency than the thicker source 25, the difference is within their combined experimental uncertainty. The unexpectedly low efficiency of source 24 was also reflected in the experimentally inferred recoil escape efficiencies reported by Reed et al. (2026a) and is examined further in Section 3.2.2. The results demonstrate excellent repeatability and suggest that the quoted uncertainties are conservative. These measurements provide the experimental benchmark for evaluating the simulated and fitted total collection-efficiency model.

**Table 5:** Experimental total $^{224}Ra$ recoil collection efficiencies from $^{228}Th$-spiked $^{239}Pu$ recoil-ion sources on Si substrates using DICE 2.0. Where multiple collection measurements were performed, the reported collection efficiency is their inverse-variance-weighted mean.

| Source ID | Thickness [nm] | Collection efficiency [%] |
| --- | --- | --- |
| 23 | 6.4(9) | 33.3(43) |
| 24 | 15.2(12) | 18.8(20) |
| 25 | 24.7(23) | 23.5(53) |
| 26 | 45(4) | 10.9(11) |
| 27 | 100(10) | 4.92(79) |
| 28 | 115(9) | 4.25(219) |
| 29 | 149(13) | 4.52(87) |

Self-sputtered $^{239}Pu$ was detected for the three thickest sources (27–29). The measured collected yields increased from 161(22) to 304(35) and to 397(43) atoms per α-decay at source thicknesses of 100(10), 115(9) and 149(13) nm, respectively. The corresponding area-normalised yields (Figure 11) were 54.8(7.6), 126(14) and 155(17) atoms $cm^{-2}$ per α-decay, showing that the increase was not solely attributable to differences in source area. Estimated emitted yields, calculated using the simulated transmission efficiencies and the assumed unity retention efficiency described in Section 2.3.1, were 172(24), 326(39) and 425(48) atoms per α-decay, respectively. These emitted yields are estimates rather than direct measurements. The complete self-sputtering dataset, including collected and estimated emitted rates and area-normalised quantities, is provided in the Supplementary Information (Table S5). Although the collected and estimated emitted yields increase across the three sources, the measurements are insufficient to establish a functional thickness dependence or identify saturation. All three sources also exhibited substantial cracking and partial delamination (Reed et al., 2026a), which may influence local thickness, surface geometry and recoil-transport pathways. Consequently, the observed increase cannot safely be attributed to source thickness alone. The emission of more than one $^{239}Pu$ atom per source α-decay is physically possible because self-sputtering involves collision cascades rather than the emission of only the primary recoil daughter. The heavy recoil nucleus transfers energy to neighbouring Pu atoms through successive nuclear collisions, initiating displacement cascades (Robinson and Torrens, 1974). A single recoil nucleus can therefore displace multiple source atoms, several of which may reach an exposed source surface with sufficient energy to escape. The number of atoms sputtered per decay consequently depends on the recoil production depth, subsequent collision cascade and local source morphology.

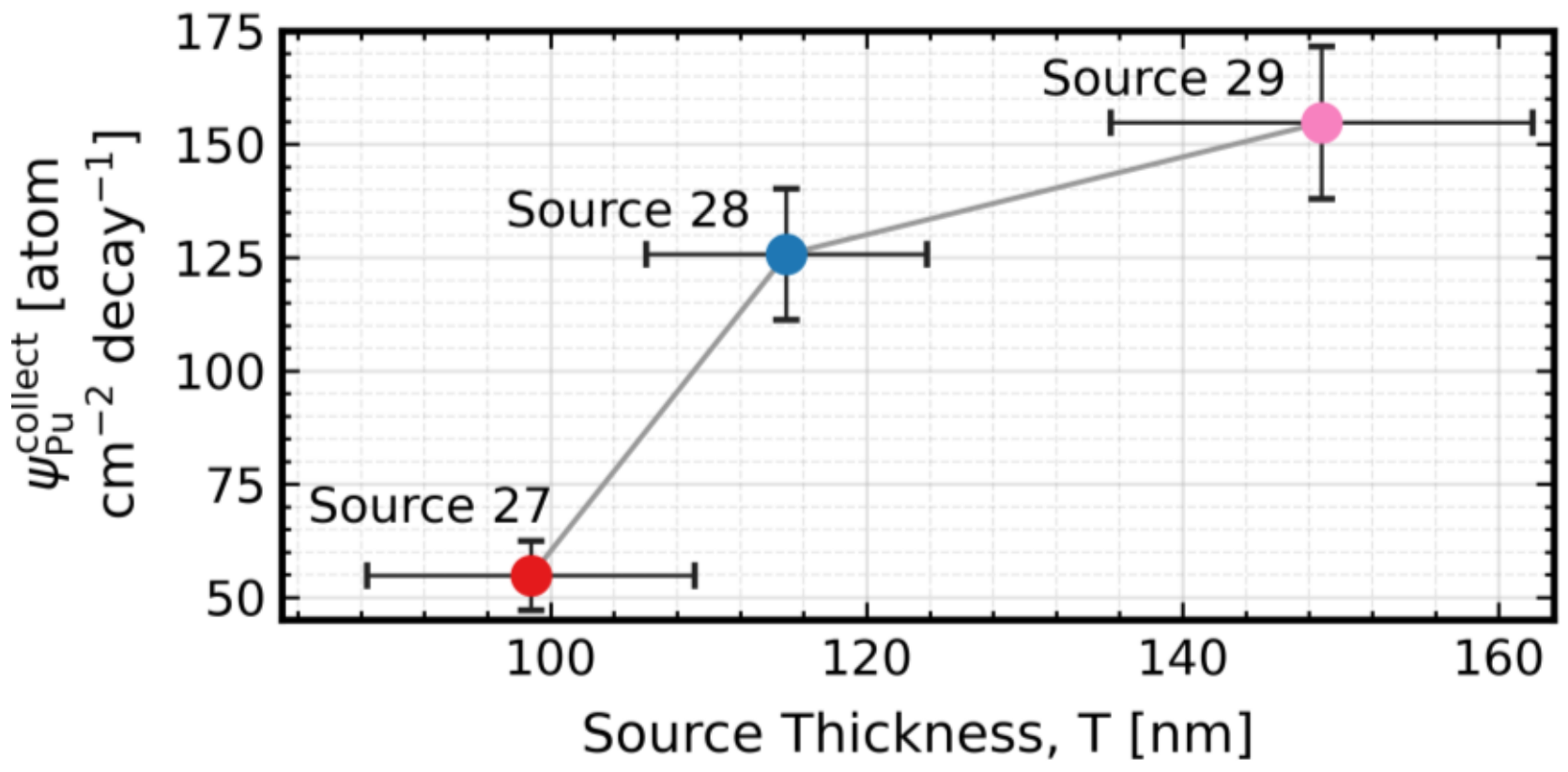

**Figure 11:** Measured $^{239}Pu$ self-sputtering yield collected within the collection assembly as a function of $^{228}Th$-spiked $^{239}Pu$ recoil-ion source thickness on Si substrates. The yield is normalised to the number of source α-decays during the collection period and the exposed source area. Results are shown for the three thickest sources (27–29). Error bars represent $\pm 1\sigma$ uncertainties in source thickness and collected yield.

The association between detected self-sputtering and the extensively cracked morphology of sources 27–29 reported in Reed et al. (2026a) is noteworthy, although the present measurements cannot establish a causal relationship. Cracks and delaminated regions may alter local pathways through which displaced Pu atoms reach an exposed surface, potentially influencing the sputtering yield. However, the following section (Section 3.2.2) shows that experimentally measured total $^{224}Ra$ collection efficiencies for these same sources remain consistent with the simulated predictions. The two observables describe different processes: $^{239}Pu$ self-sputtering involves the displacement and ejection of source atoms through collision cascades, whereas $^{224}Ra$ total collection efficiency describes the subsequent escape, transmission and retention of primary daughter recoil ions. The present results therefore do not establish a general enhancement of recoil collection associated with source cracking, and the extent to which source morphology influences the observed self-sputtering remains unresolved. Substrate-dependent self-sputtering could not be assessed because all experimental sources were deposited on Si substrates and the simulations did not explicitly resolve the atomic-displacement cascades responsible for sputtering.

### *3.2.2. Experimental validation of the total $^{224}Ra$ recoil collection efficiency model*

Figure 12(a) compares the model for total $^{224}Ra$ recoil collection efficiency for a Si substrate obtained using primary configuration (i) (Section 3.1.4) with the experimentally measured efficiencies for the seven $^{228}$Th-spiked $^{239}$Pu sources on Si substrates listed in Table 5. Since the experiment measures only total collection efficiency, this comparison evaluates the combined model rather than the escape, transmission or retention components independently. Across the seven sources, the RMS residual is 3.78 percentage points and the mean residual is -1.02 percentage points, indicating a small overall overprediction. Six of the seven experimental efficiencies agree with the model predictions within 1.5 combined standard uncertainties. The largest discrepancy occurs for source 24 at 15.2(12) nm, with a residual of -8.90 percentage points (-3.75σ), accounting for approximately 80 % of the sum of squared residuals. The two independent measurements for this source are mutually consistent and combine to 18.8(20) %, suggesting that the deviation is reproducible. This point should therefore be treated as an isolated model-data discrepancy rather than as representative of the overall agreement. Its origin cannot be established from the present data but may reflect differences between the idealised simulated layer and the experimental source. Excluding source 24, the RMS residual decreases to 1.9 percentage points, with no apparent systematic dependence on source thickness among the remaining measurements. The residuals are summarised in Table S6 of the Supplementary Information.

Figures 12(b) and 12(c) show the corresponding experimental comparisons for the efficiency models obtained using alternative Geant4 configurations (ii) and (iii), respectively. Configuration (ii), employing Ziegler–Biersack–Littmark (ZBL)-screened Coulomb interatomic scattering, systematically overpredicts the measured collection efficiencies, whereas configuration (iii), which combines MSC with explicit nuclear stopping, systematically underpredicts them. The RMS residuals are 6.70 and 9.81 percentage points, respectively, compared with 3.78 percentage points for configuration (i). The physics configurations are described in Appendix A.1, and their experimental comparison is discussed in detail in Appendix A.3.

Overall, the comparison demonstrates the sensitivity of predicted total recoil collection efficiency to the treatment of low-energy scattering and stopping. Configuration (i) provides the closest agreement with the experimental measurements and should therefore be adopted for subsequent quantitative recoil collection-efficiency predictions for the investigated recoil-ion energy range and collection system. The experimental agreement supports the combined modelling framework and provides a basis for its application to other recoil-ion populations, including the $^{235m}$U simulations presented in the Supplementary Information.

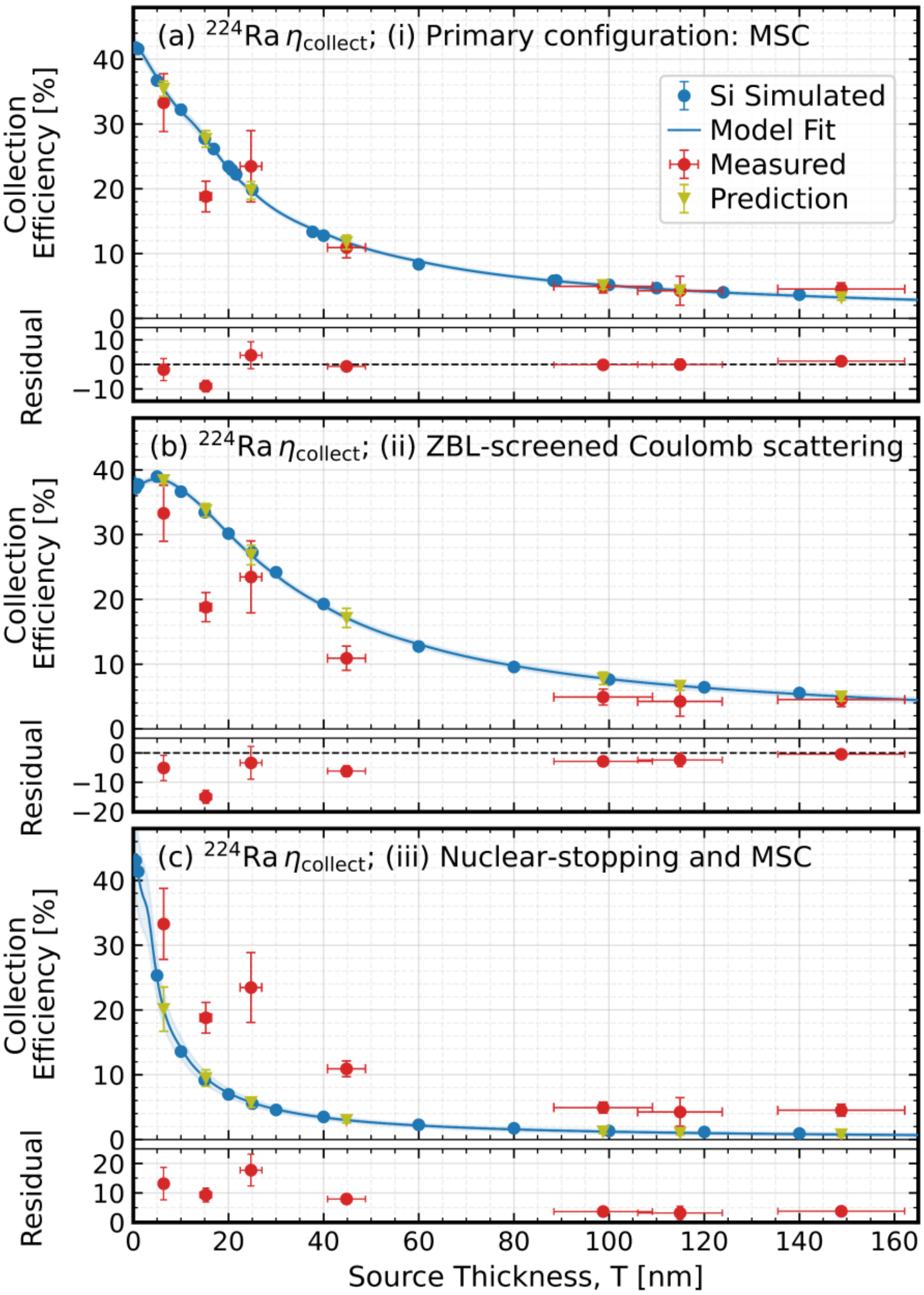

**Figure 12:** Simulated and experimentally measured total $^{224}Ra$ recoil collection efficiencies as functions of source-layer thickness for $^{239}Pu$ recoil-ion sources on Si substrates. Simulated results and corresponding efficiency models are presented for (a) primary configuration (i), (b) configuration (ii), and (c) configuration (iii). The physics configurations and associated efficiency modelling are described in Sections 2.2.1–2.2.2 and Appendix A.1. Total collection efficiency is modelled as the product of the fitted escape, transmission, and retention efficiencies. Experimental efficiencies are given in Table 5. Triangles indicate model predictions at the experimental source thicknesses, with vertical error bars including propagated parameter uncertainty, residual scatter and source-thickness uncertainty ($1\sigma$). Residual panels show measured minus predicted efficiencies in percentage points. Shaded bands represent the $\pm 1\sigma$ predictive uncertainty of the fitted model, combining propagated parameter uncertainty

and residual scatter in quadrature. Legend applies to all plots.

# 4. Conclusions

This work develops and experimentally validates a thickness-dependent recoil-transport framework for predicting recoil collection from α-emitting thin-film sources. The framework converts discrete Geant4 recoil histories into continuous, physically interpretable efficiency functions, enabling predictions at source thicknesses for which no explicit simulation has been performed. Its central feature is to describe the sequential stages of recoil collection separately, rather than representing the overall efficiency with a single empirical function. In particular, a depth-averaged error-function survival model is developed for the non-substrate-intersecting escape population. Motivated by projected-range straggling and the uniform distribution of recoil birth depths throughout the source layer, this model provides an interpretable description of recoil escape as a function of source thickness. A stretched-exponential model describes the more complex substrate-intersecting escape population, which combines transport through the source layer, substrate collisions and subsequent transport following backscattering. The two conditional escape efficiencies are recombined using their simulated population fractions to give total escape efficiency, while transmission and retention are described by separate exponential approach-to-saturation functions. The total collection efficiency is then obtained from the product of these sequential conditional probabilities, without introducing an additional independent fit or assuming statistical independence between the stages. Together, these models provide a computationally efficient means of describing complex recoil transport over a continuous source thickness range.

For $^{224}Ra$, the non-substrate-intersecting escape population exhibits effectively substrate-independent behaviour, whereas the substrate-intersecting population shows pronounced substrate dependence and accounts for the substrate-related separation in total escape efficiency at small and intermediate source thicknesses. The Ta and U substrates favour substrate-assisted escape relative to Si and Ti in the thin-layer regime, consistent with differences in recoil–substrate collision kinematics. Following source escape, transmission rapidly approaches a common limiting efficiency of 93.4(1) %, while retention increases more gradually towards a common value of 64.6(2) % across the substrates studied. Combining the fitted components reproduces the simulated total collection efficiencies with RMSE values of 0.27–0.40 percentage points and maximum deviations below 0.75 percentage points. The agreement demonstrates that the component-specific functions capture the thickness dependence of the simulated transport processes while retaining their physical interpretation.

Beyond providing continuous efficiency predictions, the simulations identify how source and collection-system properties can be adjusted to improve recoil collection. Substrate selection is particularly important in the thin-source regime, where substrate-assisted escape contributes to the total escaping population. For the recoil-ion-substrate combinations investigated, substrates with atomic masses closer to that of the recoil ion favour backscattering and can increase substrate-assisted escape; Ta provides the highest total collection efficiencies in the thin-source regime among the substrates studied. The simulations also show that the energy distribution of escaping recoil ions changes with source thickness and substrate material, directly affecting their probability of retention after reaching the collection assembly. For the present collection assembly, the retention probability increases sharply when recoil ions enter with kinetic energies $< 3$ keV. If a lighter source substrate such as Si is required, retention could therefore be improved by reducing the kinetic energy of the recoil ions before they reach the assembly. Further improvements in transmission and retention could be achieved through optimisation of the collection-assembly geometry and material. Increasing its angular acceptance through a larger or less planar geometry can improve transmission, while appropriate selection of assembly material can balance energy loss, backscattering and implantation. Where recoil ions are not retained on their first intersection, a geometry that permits repeated interactions can progressively reduce their energy and increase the probability of eventual implantation. These results demonstrate that source thickness, substrate composition, collection-assembly material and assembly geometry are coupled design variables, but that their individual effects can be examined and optimised through the separate efficiency components of the framework.

Experimental comparison with seven $^{228}Th$-spiked $^{239}Pu$ sources provides validation of the combined model, with the experimentally measured and model-predicted total $^{224}Ra$ recoil collection efficiencies giving a mean residual of -1.02 percentage points and an RMS residual of 3.78 percentage points. Six of seven measurements agree with predictions within 1.5 combined standard uncertainties. The measurement for source 24 at 15.2(12) nm is a reproducible, source-specific deviation, with a residual of -8.90 percentage points ($-3.75\sigma$), despite excellent agreement between its independent repeat measurements. Excluding this anomalous source, the remaining six measurements are reproduced with an RMS residual of 1.9 percentage points and show no systematic dependence on source thickness. This level of agreement supports the use of the framework for quantitative total collection-efficiency predictions for the investigated source and collection configuration. The alternative physics configurations (ii) and (iii) demonstrate the sensitivity of predicted total collection efficiency to the treatment of low-energy scattering and stopping: configuration (ii), employing ZBL-screened Coulomb binary collisions, overpredicts all seven measurements, whereas configuration (iii), with the separate Geant4 nuclear-stopping process explicitly enabled, underpredicts all seven. Of the configurations tested, the primary configuration (i) provides the closest agreement for the present system. The experimental validation applies to the combined total collection efficiency; the individual component efficiencies are derived from the simulations and have not been independently validated experimentally.

The validated framework was also independently applied to simulated $^{235m}U$ recoil ions produced within $^{239}Pu$ source layers deposited on a Si substrate. The resulting thickness-dependent escape, transmission, retention and total collection models, presented in the Supplementary Information, demonstrate its applicability to a second recoil nuclide and provide a basis for predictions relevant to DICE 2.0 measurements.

Experimental measurements also detected self-sputtered $^{239}Pu$ from the three thickest $^{228}Th$-spiked $^{239}Pu$ sources, providing evidence of recoil-induced displacement and ejection of source atoms through collision cascades. Although these measurements are insufficient to establish a general thickness dependence, they provide further insight into recoil-induced processes occurring within the source layer.

Overall, this work establishes a practical and experimentally tested framework for predicting recoil escape and collection as functions of source thickness. By combining physically motivated and empirical component models, it retains the essential distinction between in-layer transport, substrate-assisted escape, transmission and retention, while avoiding the need to repeat detailed angle- and energy-resolved transport analyses for every thickness of interest. Once parameterised, the framework provides a straightforward route from the number of recoil ions produced to the expected number collected, while its component-level predictions identify how source and apparatus configurations can be tuned to maximise recoil escape and collection rates. It therefore offers a useful basis for the design and optimisation of α-recoil-ion sources and collection systems, with particular relevance to experiments involving rare, short-lived, and ultra-low-energy nuclear states such as $^{235m}U$ and $^{229m}Th$.

# Declaration of Competing Interest

The authors declare no conflict of interest in this work.

# Funding

This project has received funding from the European Union’s Horizon 2020 Research and Innovation Programme under grant agreement number 861198, project ‘LISA’ (Laser Ionization and Spectroscopy of Actinides) Marie Sklodowska-Curie Innovative Training Network (ITN). Open Access funding enabled and organised by Projekt DEAL.

# Data availability

The data supporting the findings of this study are available within the paper and its Supplementary Information. Additional data are available from the corresponding author, L.E. Reed, upon reasonable request.

# CRediT authorship contribution statement

Lauren E. Reed: Conceptualisation, Data Curation, Investigation, Methodology, Formal analysis, Funding acquisition, Project administration, Software, Supervision, Validation, Visualisation, Writing – original draft, Writing – review & editing. Dennis Renisch: Conceptualisation, Investigation, Resources, Supervision, Writing – review & editing. Clemens Zirbes: Conceptualisation, Investigation, Resources, Writing – review & editing. Jean Velten: Conceptualisation, Software, Writing – review & editing. Christoph E. Düllmann: Conceptualisation, Funding acquisition, Supervision, Writing – review & editing. All authors approved the final version of the manuscript and accept responsibility for its content.

# Appendix A. Sensitivity to the treatment of low-energy recoil-ion transport

## *A.1. Physics configurations and efficiency modelling*

To assess the sensitivity of simulated recoil transport to the treatment of low-energy scattering and stopping, two alternative Geant4 physics configurations, (ii) and (iii), were investigated for $^{224}Ra$ recoil ions and compared with the primary configuration (i) described in Section 2.2.1. The three configurations are summarised in Table A.1. Configuration (i) uses electronic stopping and MSC, without explicitly enabling the separate Geant4 nuclear-stopping process. Configuration (ii) replaces MSC with explicit screened-Coulomb binary collisions using the Ziegler–Biersack–Littmark (ZBL) screening function, an approach related to the interatomic-scattering methods employed in TRIM/SRIM calculations (Mendenhall and Weller, 2005; Ziegler et al., 1985, 2010), whereas configuration (iii) retains MSC and explicitly enables the separate Geant4 nuclear-stopping process.

**Table A.1:** Comparison of the Geant4 physics configurations investigated for $^{224}Ra$ recoil-ion transport.

| Physics treatment | Configuration (i) | Configuration (ii) | Configuration (iii) |
| --- | --- | --- | --- |
| Electronic stopping | Enabled | Enabled | Enabled |
| Multiple scattering | Enabled | Disabled | Enabled |
| ZBL-screened Coulomb interatomic scattering | Not employed | Employed | Not employed |
| Geant4 nuclear-stopping process | Not explicitly enabled | Explicitly Disabled | Explicitly Enabled |

Each alternative configuration used 50,000 recoil histories per substrate at each simulated source thickness, with the remaining simulation settings and recoil classification procedures unchanged. The conditional efficiency definitions and binomial likelihood-based parameter-estimation procedure described in Sections 2.2.1 and 2.2.2, respectively, were retained. For all independently fitted efficiency components, parameter uncertainties were estimated using the binomial bootstrap resampling approach described for transmission and retention in Section 2.2.2. The remaining efficiency models were unchanged (Eqs. (3)–(7)). For non-substrate-intersecting escape, the error-function survival model was replaced by a depth-averaged Gamma projected-range survival model, allowing for positively skewed projected-range distributions (Dagpunar, 2019):

$$\boxed{\eta_{\text{esc, ns}}^{\text{fit}}(T) = \varepsilon_{\text{ns}} \left[ Q\left(a, \frac{T}{b}\right) + \frac{ab}{T} P\left(a+1, \frac{T}{b}\right) \right]^{m_{\text{ns}}}}, \tag{A.1}$$

where $a$ and $b$ are the dimensionless shape parameter and the length-scale parameter of the Gamma distribution, respectively, giving a mean projected range of $ab$ and a standard deviation of $b\sqrt{a}$. $Q(a, x)$ and $P(a, x)$ denote the regularised upper and lower incomplete Gamma functions, respectively. $Q$ describes the probability that a recoil ion has sufficient outward projected range to escape from a given birth depth, while $P$ appears in the analytical solution when averaging this probability over the uniformly populated source thickness. $\varepsilon_{\mathrm{ns}}$ is the thin-layer limiting amplitude, and $m_{\mathrm{ns}}$ is the dimensionless transport-shape exponent. The Gamma distribution therefore provides an effective representation of changes in the projected-range distribution associated with the different treatments of nuclear scattering and stopping, rather than a microscopic description of recoil transport.

### *A.2. Influence of physics configuration on simulated recoil transport*

The two alternative physics configurations produced noticeable changes in the simulated recoil transport compared with the primary configuration (i). For both configurations, the non-substrate-intersecting escape efficiency (Figures S6(a) and S7(a) of the Supplementary Information) remained effectively substrate-independent, although it decreased more rapidly from its thin-layer limit. The depth-averaged Gamma model adequately described these thickness dependences, whereas the error-function model used for configuration (i) did not provide a satisfactory description of the alternative configurations during preliminary fitting. Configuration (ii) approached a large-thickness tail similar to that obtained for configuration (i), whereas configuration (iii) exhibited a more pronounced decrease and lower escape efficiencies at large source thicknesses. The inclusion of explicit nuclear stopping in configuration (iii) may reduce the effective projected range of the recoil ions through additional energy transfer to target atoms.

The substrate-intersecting escape efficiencies (Figures S6(b) and S7(b) of the Supplementary Information) were lower than those obtained for configuration (i) and retained a clear substrate dependence, following the general ordering Si < Ti < Ta < U. This suppression was greatest for configuration (ii), while configuration (iii) exhibited a more rapid decrease with increasing source thickness. The reduced substrate-intersecting escape obtained for configuration (ii) may reflect the treatment of large-angle scattering by the ZBL-screened Coulomb collision model. Mendenhall and Weller (2005) distinguish between Lens–Jensen screening, which is suited to backscattering calculations, and ZBL screening, which is suited to nuclear straggling and implantation. Differences in the treatment of substrate backscattering are particularly relevant to this cohort because successful substrate-assisted escape requires a favourable return trajectory through the Pu layer. The resulting changes in the relative contributions of the two escape populations caused the substrate-specific models for total escape efficiency (Figures S6(c) and S7(c) of the Supplementary Information) to converge at smaller source thicknesses than for configuration (i).

Both alternative configurations produced lower transmission saturation and higher retention saturation efficiencies than configuration (i), with configuration (ii) showing the greatest differences (Figures S8 and S9). These changes are consistent with differences in the angular and kinetic energy distributions of escaping recoil ions from the respective configurations and in the subsequent treatment of scattering and implantation within the collection assembly. Unlike the explicit binary-collision approach used in configuration (ii), the MSC approach represents the cumulative effects of multiple scattering events through condensed-history changes in angular deflection and lateral displacement. Differences in the resulting trajectories and path lengths may therefore influence both source escape and collection-assembly retention.

Both alternative physics configurations reproduced the qualitative material- and thickness-dependent implantation behaviour observed for configuration (i), although the overall mean projected implantation depths approached saturation over source-thickness ranges of approximately 30–40 nm and 5–10 nm for configurations (ii) and (iii), respectively, with corresponding overall saturation values of approximately 13.4 and 3.1 nm. Over all substrates, the mean implantation depths in the saturation regime were approximately 4.6, 9.2, 13.3 and 37.3 nm for configuration (ii) and 0.8, 1.8, 2.7 and 8.1 nm for configuration (iii) in the steel, Ti, Al and plastic components, respectively. The corresponding relative implantation populations in the Ti, Al, plastic and steel components were approximately 62.6 %, 26.1 %, 11.1 % and 0.2 % for configuration (ii) and 54.7 %, 27.5 %, 17.3 % and 0.6 % for configuration (iii), respectively. As for configuration (i), no statistically significant substrate dependence was resolved in either the estimated saturated mean implantation depths or the relative implantation populations after accounting for multiple comparisons. These results demonstrate that, although the qualitative implantation behaviour is reproduced by all three configurations, the quantitative implantation characteristics remain sensitive to the choice of recoil-ion transport physics.

The competing changes in the individual efficiency components are reflected in the total collection efficiencies (Figures S10 and S11). Configuration (ii) gave slightly lower efficiencies at the smallest source thicknesses but exhibited a qualitatively similar thickness dependence to configuration (i) across the remaining investigated thickness range. Its increased retention efficiency partially compensates for the reductions in escape and transmission. For configuration (iii), the increased retention efficiency does not compensate for the suppression of source escape, resulting in lower total collection efficiencies, particularly at large source thicknesses. The substrate-specific total collection efficiency models also converge at smaller source thicknesses for both alternative configurations.

The model residuals are broadly comparable in magnitude to those obtained for configuration (i), indicating that the modelling framework adequately represents the simulated thickness dependences for all three configurations. Fit-parameter tables are not included because these alternative configurations are intended to assess sensitivity to the treatment of low-energy scattering and stopping, rather than to provide a detailed analysis of the fitted parameters for each configuration. The proposed physical interpretations remain tentative because the configurations differ in their treatment of coupled transport processes.

### *A.3. Comparison with experimental $^{224}Ra$ recoil collection efficiencies*

Figure 12(b) compares the experimental total collection efficiencies with the predictions from configuration (ii), which overpredicts all seven measurements, with an aggregate predicted-to-measured efficiency ratio of approximately 1.4. The mean residual is -5.06 percentage points, with four of the seven measurements agreeing with the predictions within 1.5 combined standard uncertainties. The largest discrepancy occurs at 15.2(12) nm, where the residual is -14.96 percentage points ($-6.66\sigma$). In contrast, configuration (iii) (Figure 12(c)) underpredicts all seven measurements, with a mean residual of +8.39 percentage points and only one measurement agreeing within 1.5 combined standard uncertainties. The corresponding residuals are summarised in Tables S7 and S8, respectively, of the Supplementary Information.

These systematic discrepancies reflect the sensitivity of the predicted total collection efficiency to the competing changes in escape, transmission and retention discussed in Appendix A.2. Although the modelling framework adequately describes the simulated efficiencies for both alternative configurations, neither reproduces the experimental total collection efficiencies as closely as configuration (i). However, agreement with experiment does not establish the accuracy of the individual simulated efficiency components, since only their combined contribution to total collection efficiency is experimentally constrained.

A comparable overprediction by TRIM-based calculations has been reported for electrodeposited recoil-ion sources. Von der Wense et al. (2015) found that TRIM systematically overestimated the measured recoil efficiencies for eight electrodeposited $^{238}U$ recoil-ion sources, with a dominant overestimation factor of approximately 1.5, comparable to that obtained for configuration (ii). However, their calculations underestimated the measured recoil activity for a separately investigated evaporated $^{233}U$ recoil-ion source by a factor of approximately 2.8. These contrasting results suggest that discrepancies between TRIM-based calculations and experimental recoil efficiencies may be influenced by source properties and preparation methods, rather than reflecting a universal bias in the simulation approach.

# Supplementary Information

**Table S1:** Geant4 $^{224}$Ra recoil collection simulation efficiency results for $^{228}$Th-spiked $^{239}$Pu source layers on a Si substrate, also broken down into the three component efficiencies calculated using the equations in Section 2.2.1. Results are reported at integer source-thickness values. Uncertainty is statistical (binomial).

| Source thickness [nm] | Escape efficiency [%] | Transmission efficiency [%] | Retention efficiency [%] | Collection efficiency [%] |
| --- | --- | --- | --- | --- |
| 1.0 | 81.73(12) | 91.51(10) | 55.61(18) | 41.58(16) |
| 5.0 | 68.44(15) | 92.93(10) | 57.69(20) | 36.70(15) |
| 10.0 | 58.23(16) | 93.25(10) | 59.34(21) | 32.22(15) |
| 15.0 | 48.68(16) | 93.42(11) | 60.98(23) | 27.74(14) |
| 20.0 | 40.23(16) | 93.31(12) | 62.48(25) | 23.45(13) |
| 25.0 | 33.52(15) | 93.22(14) | 63.48(27) | 19.83(13) |
| 40.0 | 21.10(13) | 93.42(17) | 64.76(34) | 12.76(11) |
| 60.0 | 14.17(11) | 93.27(21) | 62.99(42) | 8.32(9) |
| 100.0 | 8.61(9) | 92.69(28) | 64.83(53) | 5.17(7) |
| 110.0 | 7.80(8) | 92.96(29) | 64.45(56) | 4.67(7) |
| 124.0 | 6.79(8) | 93.80(29) | 63.05(60) | 4.02(6) |
| 140.0 | 6.08(8) | 93.31(32) | 64.27(64) | 3.65(6) |

**Table S2:** Geant4 $^{235m}$U recoil collection simulation efficiency results from $^{239}$Pu source layers on a Si substrate, also broken down into the three component efficiencies calculated using the equations from Section 2.2.1. The data are sampled at integer source-thickness values. Reported uncertainties are statistical (binomial).

| Source thickness [nm] | Escape efficiency [%] | Transmission efficiency [%] | Retention efficiency [%] | Collection efficiency [%] |
| --- | --- | --- | --- | --- |
| 1.0 | 85.36(11) | 90.91(10) | 48.70(18) | 36.52(15) |
| 5.0 | 68.42(15) | 90.31(10) | 51.67(20) | 32.63(15) |
| 10.0 | 57.19(16) | 92.29(11) | 53.95(22) | 28.48(14) |
| 20.0 | 38.43(15) | 92.71(13) | 59.34(26) | 21.14(13) |
| 40.0 | 19.85(13) | 92.21(19) | 60.17(36) | 11.01(10) |
| 60.0 | 13.31(11) | 92.63(23) | 60.42(44) | 7.45(8) |
| 80.0 | 9.93(9) | 92.46(27) | 60.10(51) | 5.52(7) |
| 100.0 | 7.90(9) | 92.53(30) | 60.27(57) | 4.40(6) |
| 120.0 | 6.70(8) | 92.85(31) | 61.46(62) | 3.82(6) |
| 140.0 | 5.73(7) | 92.63(35) | 61.98(67) | 3.29(6) |

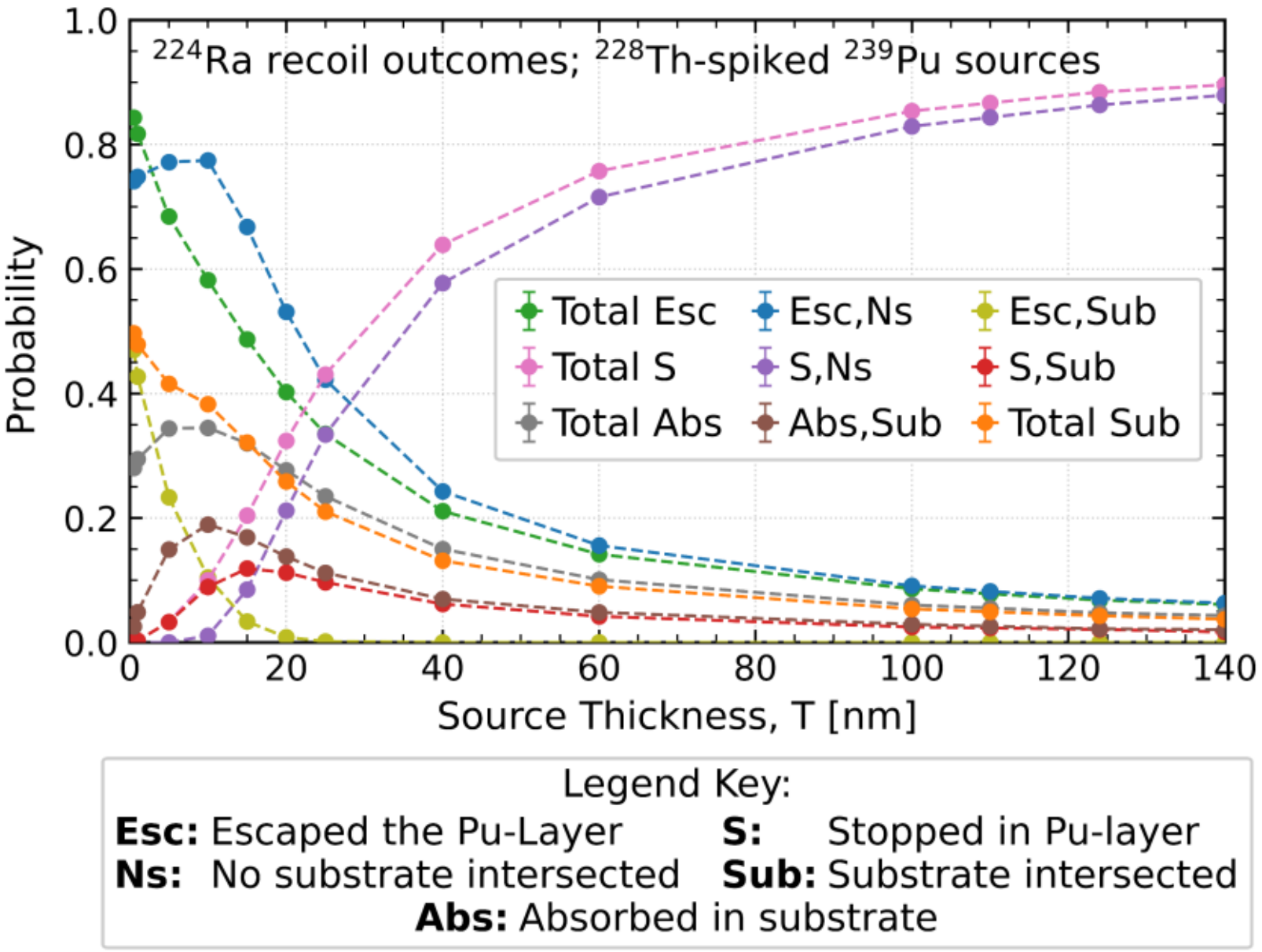

**Figure S1:** Geant4-simulated $^{224}$Ra recoil transport probabilities as a function of $^{239}$Pu source thickness for a Si substrate, broken down by cohort to illustrate the fate of $^{224}$Ra recoil ions in recoil-ion sources, as schematically shown in Figure 1. Points show the simulated probabilities of different recoil-ion transport outcomes, including whether recoil ions escape or stop in the source layer, whether they intersect the substrate at least once, and whether they are absorbed by the substrate. Dashed lines connect the per-thickness values for each component.

**Table S3:** Fitted parameters and derived characteristic source-thickness quantities for the non-substrate-intersecting and substrate-intersecting escape efficiency models for simulated $^{235\mathrm{m}}$U recoil-ion cohorts as a function of $^{239}$Pu source thickness for a Si substrate. For both models, $\varepsilon$ denotes the thin-layer limiting efficiency, $m$ is the dimensionless transport-shape exponent, $T_{50}$ is the 50 % escape efficiency thickness, and $\sigma_{\mathrm{T}}$ is the effective transition width, with subscripts ‘ns’ and ‘s’ identifying the respective cohorts. For the non-substrate-intersecting model, $R_{50}$ is the 50 % kernel escape depth and $\sigma_{\mathrm{R}}$ is the effective longitudinal range-straggling parameter. For the substrate-intersecting model, $L_{\mathrm{s}}$ is the characteristic thickness scale.

| Model | Parameter | Substrate<br>Si |
| --- | --- | --- |
| Non-substrate-intersecting | $\varepsilon_{\mathrm{ns}}$ [%] | 99.97(41) |
| | $R_{50}$ [nm] | 13.2(3) |
| | $\sigma_{\mathrm{R}}$ [nm] | 3.35(136) |
| | $m_{\mathrm{ns}}$ [a.u.] | 1.22(2) |
| | $T_{50,\,\mathrm{ns}}$ [nm] | 23.3(3) |
| | $\sigma_{\mathrm{T},\,\mathrm{ns}}$ [nm] | 22.5(6) |
| Substrate-intersecting | $\varepsilon_{\mathrm{s}}$ [%] | 78.4(57) |
| | $L_{\mathrm{s}}$ [nm] | 7.71(131) |
| | $m_{\mathrm{s}}$ [a.u.] | 1.33(44) |
| | $T_{50,\,\mathrm{s}}$ [nm] | 4.22(140) |
| | $\sigma_{\mathrm{T},\,\mathrm{s}}$ [nm] | 5.29(30) |

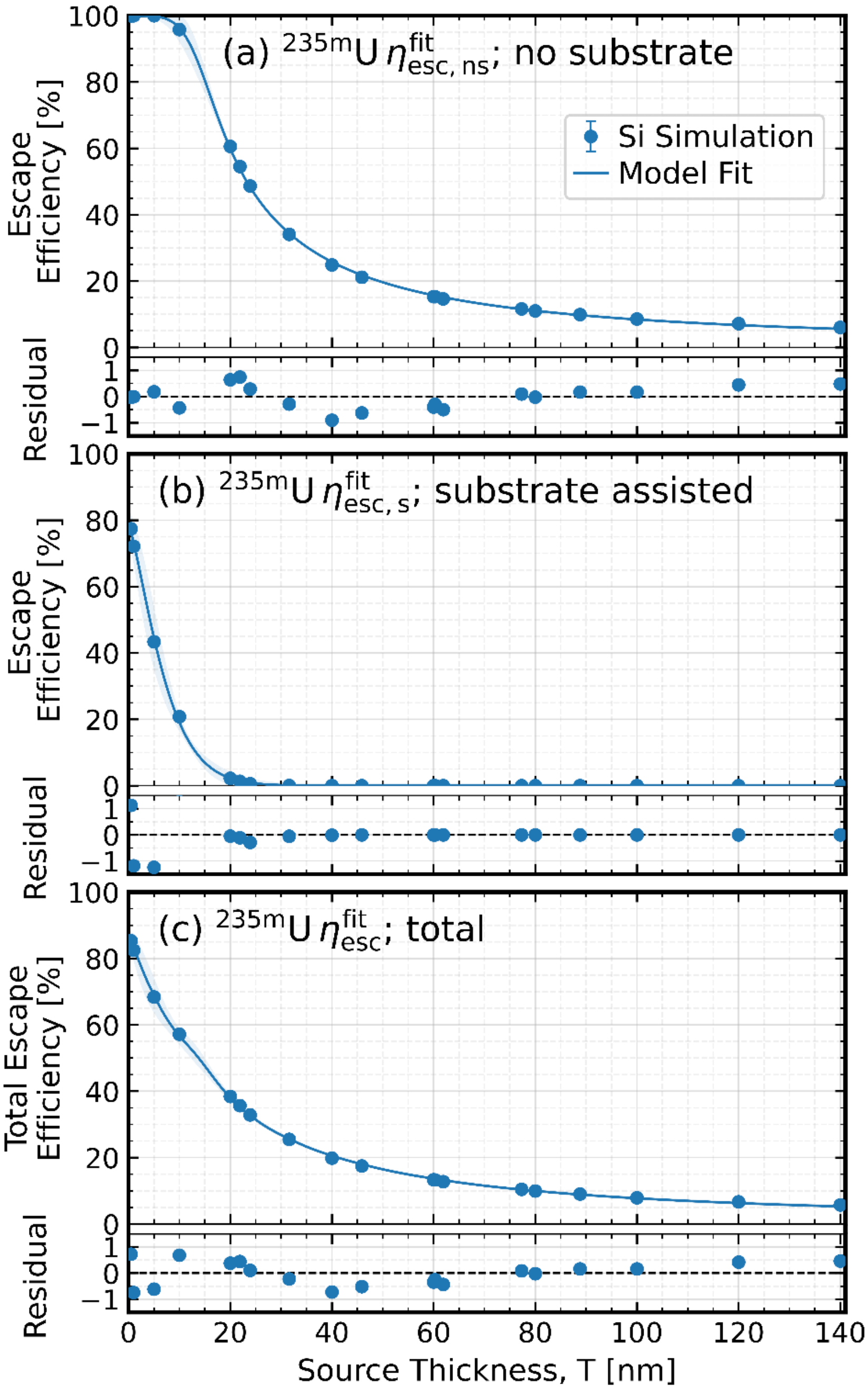

**Figure S2:** Simulated $^{235m}U$ recoil escape efficiencies as a function of $^{239}Pu$ source thickness for a Si substrate, with corresponding fitted models. (a) Conditional escape efficiency for recoil ions that never intersect the substrate. (b) Conditional escape efficiency for recoil ions that intersect the substrate at least once. (c) Total escape efficiency. Residuals show deviations between simulated points and fitted models; the $\pm 1\sigma$ predictive uncertainty bands combine propagated parameter uncertainty and residual scatter in quadrature. Legend applies to all plots.

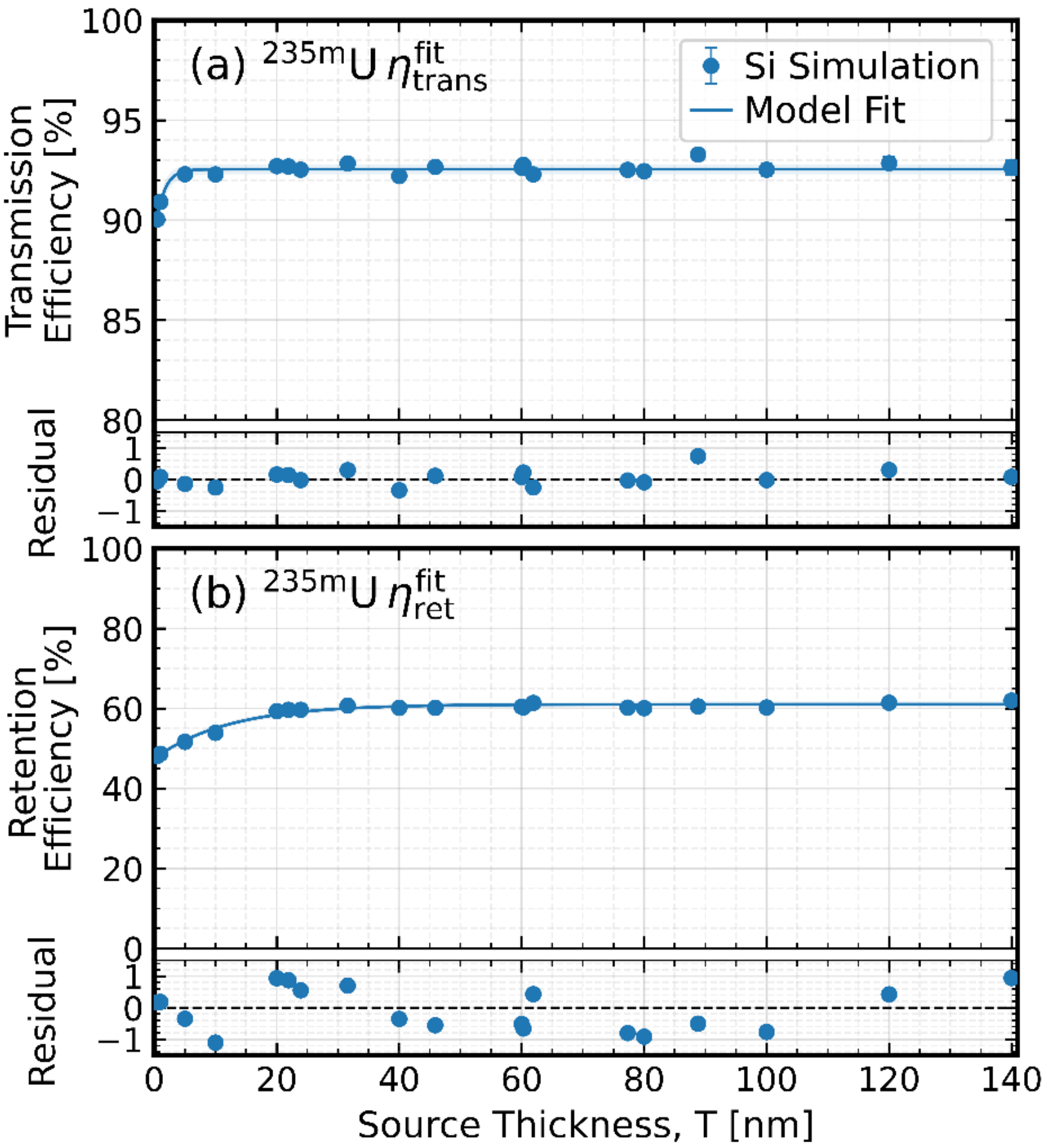

**Figure S3:** Simulated $^{235m}U$ recoil transmission and retention efficiencies as functions of $^{239}Pu$ source thickness for a Si substrate, with corresponding fitted models. (a) Conditional transmission efficiency. (b) Conditional retention efficiency. Residuals show deviations between simulated points and fitted models; the $\pm 1\sigma$ predictive uncertainty bands combine propagated parameter uncertainty and residual scatter in quadrature. Legend applies to all plots.

**Table S4:** Fitted parameters for the transmission and retention efficiency models applied to the corresponding simulated $^{235m}U$ recoil-ion cohorts as a function of $^{239}Pu$ source thickness for a Si substrate. Transmission is conditional on source escape, and retention is conditional on at least one collection-assembly intersection. For transmission, $t_0$ and $t_\infty$ denote the thin-layer limiting and saturation efficiencies, respectively, while $L_t$ is the characteristic thickness scale of the transition. For retention, $r_0$, $r_\infty$, and $L_r$ denote the corresponding quantities.

| Model | Parameter | Substrate<br>Si |
| --- | --- | --- |
| Transmission | $t_0$ [%] | 89.1(5) |
| | $t_\infty$ [%] | 92.6(1) |
| | $L_t$ [nm] | 1.41(51) |
| Retention | $r_0$ [%] | 47.4(1) |
| | $r_\infty$ [%] | 61.0(1) |

| | |
|---|---|
| $L_{\mathrm{r}}$ [nm] | 12.2(4) |

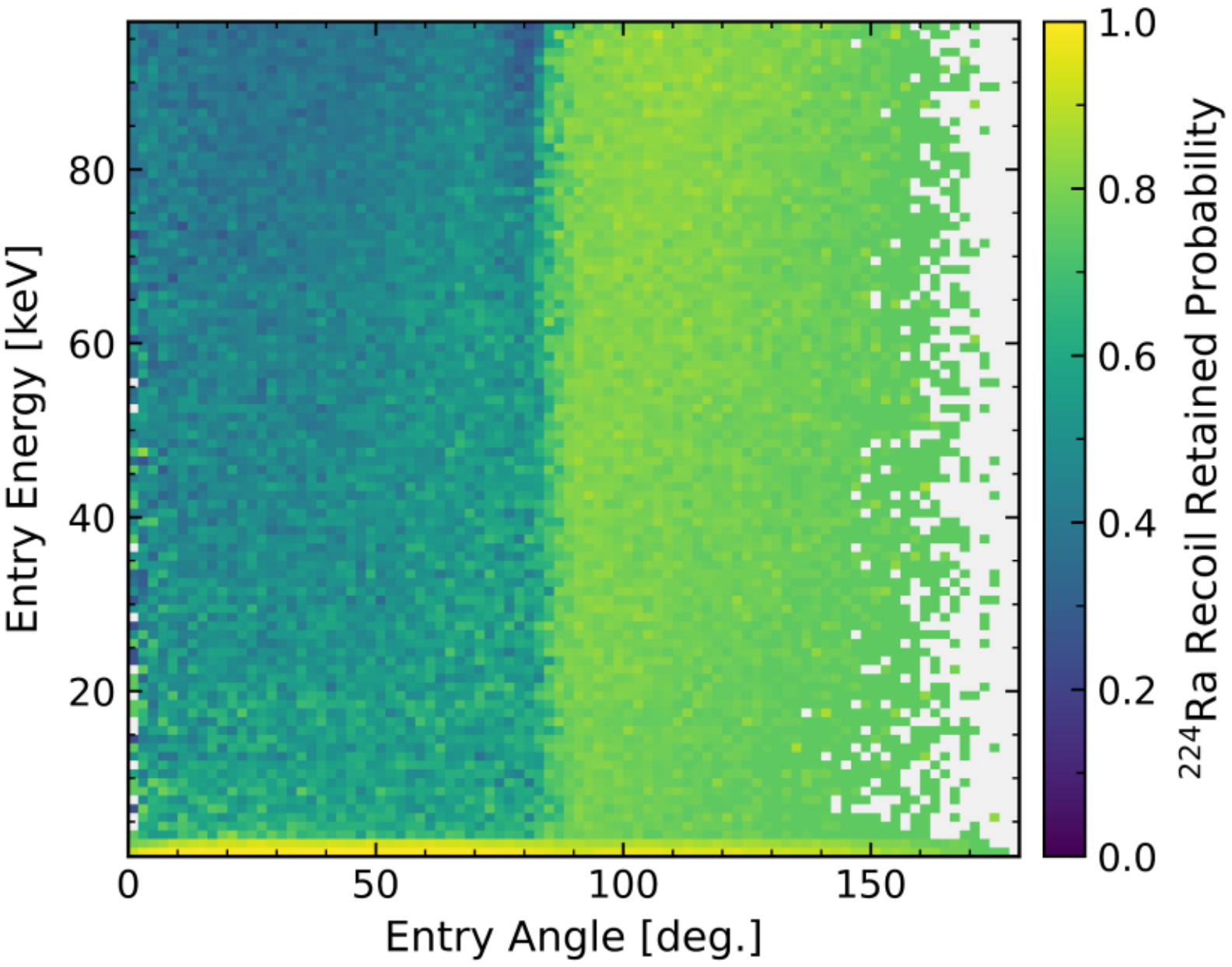

**Figure S4:** Simulated $^{224}$Ra recoil-ion retention probability from $^{239}$Pu layers on a Si substrate as a function of recoil-ion entry angle and kinetic energy at collection-assembly intersection. The probability is conditional on the recoil ion intersecting the collection assembly (being transmitted). The map was constructed using 2° angular and 1 keV energy bins, with equal weighting across source-thickness simulations. Bins containing no transmitted events are shown as no data. 0° is directed towards the collection assembly, 90° is parallel to the source surface, and 180° is directed towards the substrate.

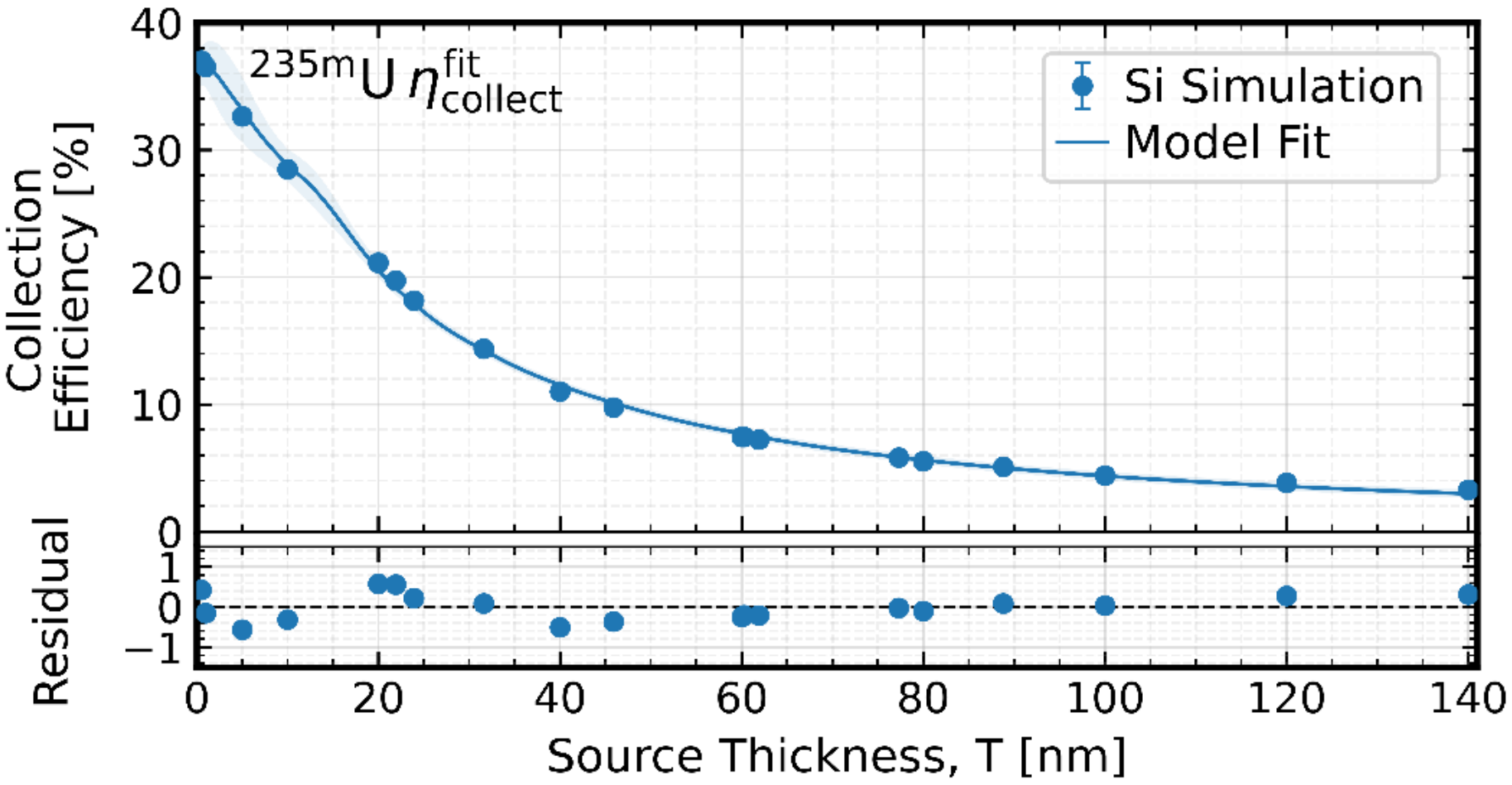

**Figure S5:** Simulated total $^{235m}$U recoil collection efficiency as a function of $^{239}$Pu source thickness for a Si substrate, with the fitted model. Total collection efficiency is modelled as the product of the fitted escape, transmission, and retention efficiencies. Residuals show deviations between simulated points and the fitted model; the $\pm 1\sigma$ predictive uncertainty bands combine propagated component-parameter uncertainty

and residual scatter in quadrature.

**Table S5:** $^{239}$Pu self-sputtering results for $^{228}$Th-spiked $^{239}$Pu recoil-ion sources 27–29 on Si substrates. Collected quantities are measured values obtained from α-spectrometry, whereas emitted quantities are estimates derived using the simulated transmission efficiencies and the assumed unity retention efficiency. The table reports self-sputtering rates ($R_{\mathrm{Pu}}$), yield ($Y_{\mathrm{Pu}}$), source-area-normalised rate densities ($\phi_{\mathrm{Pu}}$), and area-normalised yields ($\psi_{\mathrm{Pu}}$), as defined by Eqs. (9a)–(9e). Uncertainties are ±1σ.

| Source ID | Thickness [nm] | Emitted or collected [emit/collect] | $R_{\mathrm{Pu}}$ [atom $s^{-1}$] | $Y_{\mathrm{Pu}}$ [atom $decay^{-1}$] | $\phi_{\mathrm{Pu}}$ [atom $cm^{-2}$ $s^{-1}$] | $\psi_{\mathrm{Pu}}$ [atom $cm^{-2}$ $decay^{-1}$] |
|---|---|---|---|---|---|---|
| 27 | 100(10) | emit | $3.57 \cdot 10^7(33)$ | 172(24) | $1.22 \cdot 10^7(13)$ | 58.7(83) |
| | | collect | $3.33 \cdot 10^7(33)$ | 161(22) | $1.14 \cdot 10^7(11)$ | 54.8(76) |
| 28 | 115(9) | emit | $6.91 \cdot 10^7(66)$ | 326(39) | $2.86 \cdot 10^7(27)$ | 135(16) |
| | | collect | $6.45 \cdot 10^7(58)$ | 304(35) | $2.67 \cdot 10^7(24)$ | 126(14) |
| 29 | 149(13) | emit | $12.2 \cdot 10^7(9)$ | 425(48) | $4.77 \cdot 10^7(36)$ | 166(19) |
| | | collect | $11.4 \cdot 10^7(8)$ | 397(43) | $4.45 \cdot 10^7(31)$ | 155(17) |

**Table S6:** Residual summary between the experimental total $^{224}$Ra recoil collection efficiency from $^{228}$Th-spiked $^{239}$Pu sources of defined thickness on a Si substrate and the fitted model's total $^{224}$Ra recoil collection efficiency prediction at each experimental thickness**.**

| Experimental source thickness [nm] | Combined uncertainty [pp] | Residual [pp] | Standardised residual [a.u.] |
|---|---|---|---|
| 6.4(9) | 4.46 | -2.15 | -0.48 |
| 15.2(12) | 2.37 | -8.90 | -3.75 |
| 24.7(23) | 5.49 | + 3.71 | +0.68 |
| 45(4) | 1.58 | -0.83 | -0.53 |
| 100(10) | 1.01 | -0.21 | -0.21 |
| 115(9) | 2.24 | -0.08 | -0.03 |
| 149(13) | 0.98 | +1.30 | +1.33 |

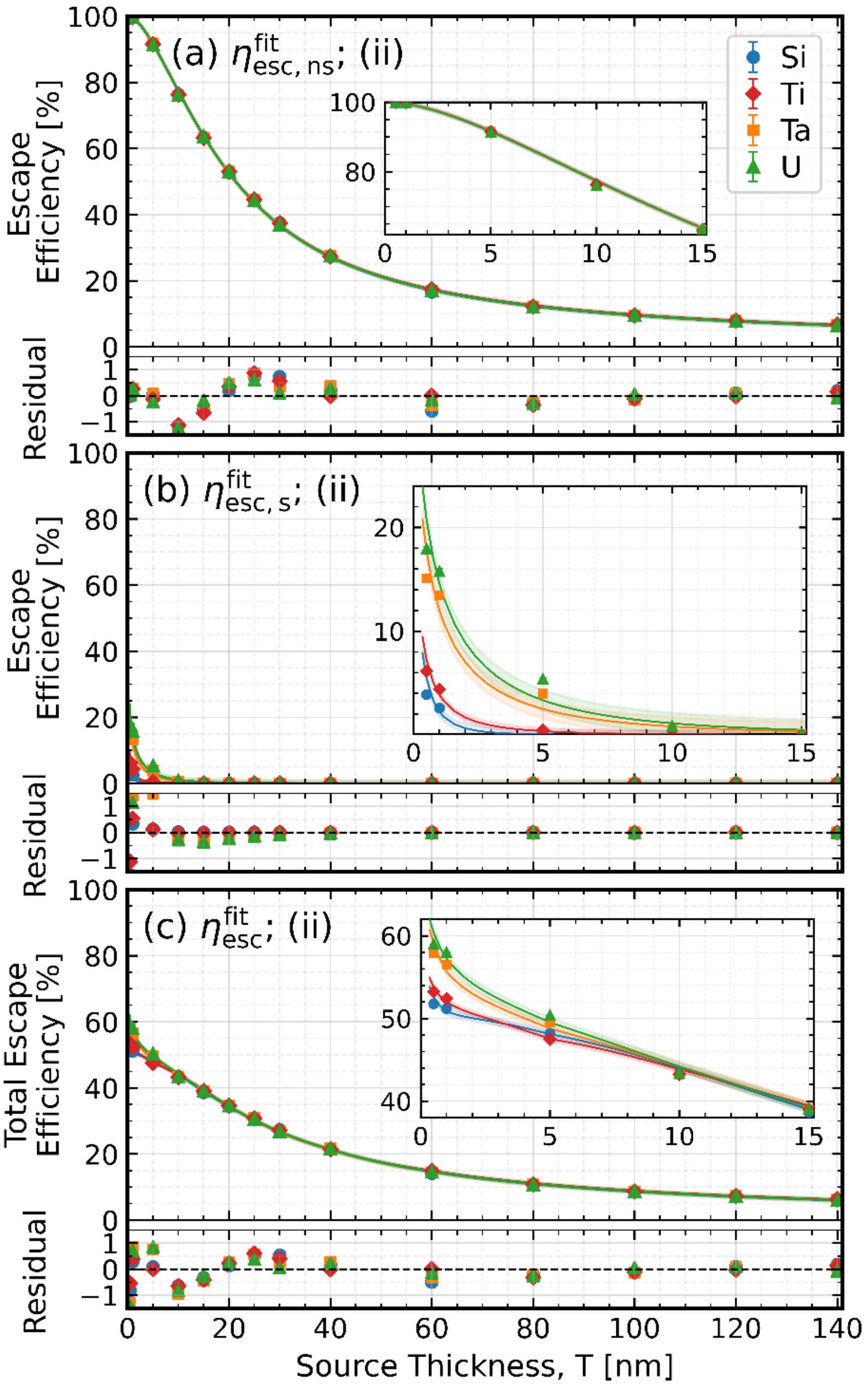

**Figure S6:** Simulated $^{224}Ra$ recoil escape efficiencies as a function of $^{239}Pu$ source thickness for Si, Ti, Ta, and U substrates, with corresponding fitted models. (a) Conditional escape efficiency for recoil ions that never intersect the substrate. (b) Conditional escape efficiency for recoil ions that intersect the substrate at least once. (c) Total escape efficiency. Insets expand the $T = 0 – 15$ nm region. Residuals show deviations between simulated points and fitted models; the $\pm 1\sigma$ predictive uncertainty bands combine propagated parameter uncertainty and residual scatter in quadrature. Fitted data were obtained using configuration (ii), described in Appendix A.1, which employs ZBL-screened Coulomb interatomic scattering for low-energy ions, with multiple scattering and the Geant4 nuclear-stopping process disabled. Legend applies

to all plots.

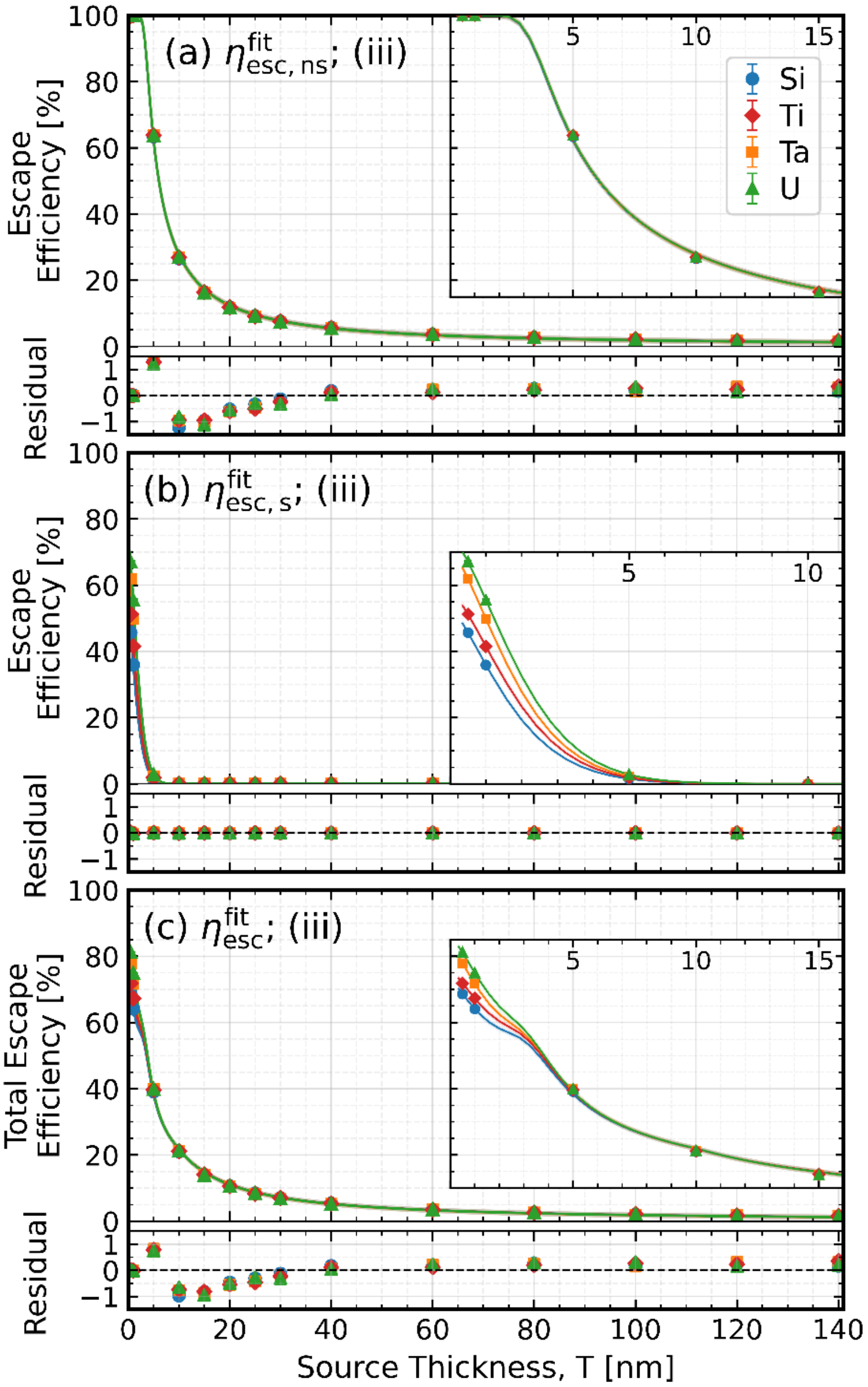

**Figure S7:** Simulated $^{224}Ra$ recoil escape efficiencies as a function of $^{239}Pu$ source thickness for Si, Ti, Ta, and U substrates, with corresponding fitted models. (a) Conditional escape efficiency for recoil ions that never intersect the substrate. (b) Conditional escape efficiency for recoil ions that intersect the substrate at least once. (c) Total escape efficiency. Insets expand the small source-thickness region, with the y axis scaled to the main plot. Residuals show deviations between simulated points and fitted models; the $\pm 1\sigma$ predictive uncertainty bands combine propagated parameter uncertainty and residual scatter in quadrature. Fitted data were obtained using configuration (iii), described in Appendix A.1, with the ZBL collision treatment

omitted, the Geant4 nuclear-stopping process explicitly enabled and multiple scattering retained. Legend applies to all plots.

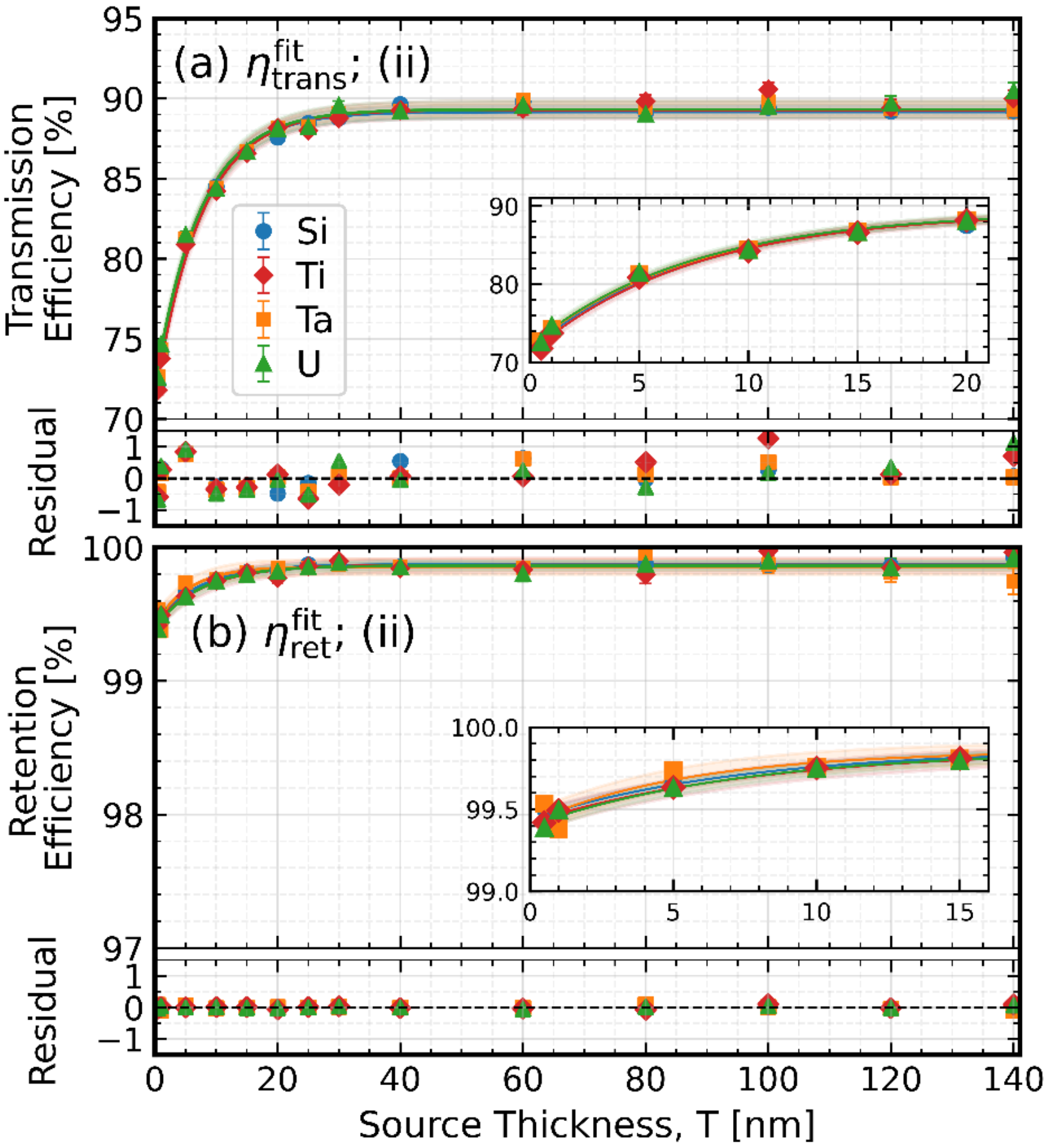

**Figure S8:** Simulated $^{224}Ra$ recoil transmission and retention efficiencies as functions of $^{239}Pu$ source thickness for Si, Ti, Ta, and U substrates, with corresponding fitted models. (a) Conditional transmission efficiency. (b) Conditional retention efficiency. Insets expand the small source-thickness region. Residuals show deviations between simulated points and fitted models; the $\pm 1\sigma$ predictive uncertainty bands combine propagated parameter uncertainty and residual scatter in quadrature. Fitted data were obtained using configuration (ii), described in Appendix A.1, which employs ZBL-screened Coulomb interatomic scattering for low-energy ions, with multiple scattering and the Geant4 nuclear-stopping process disabled. Legend applies to all plots.

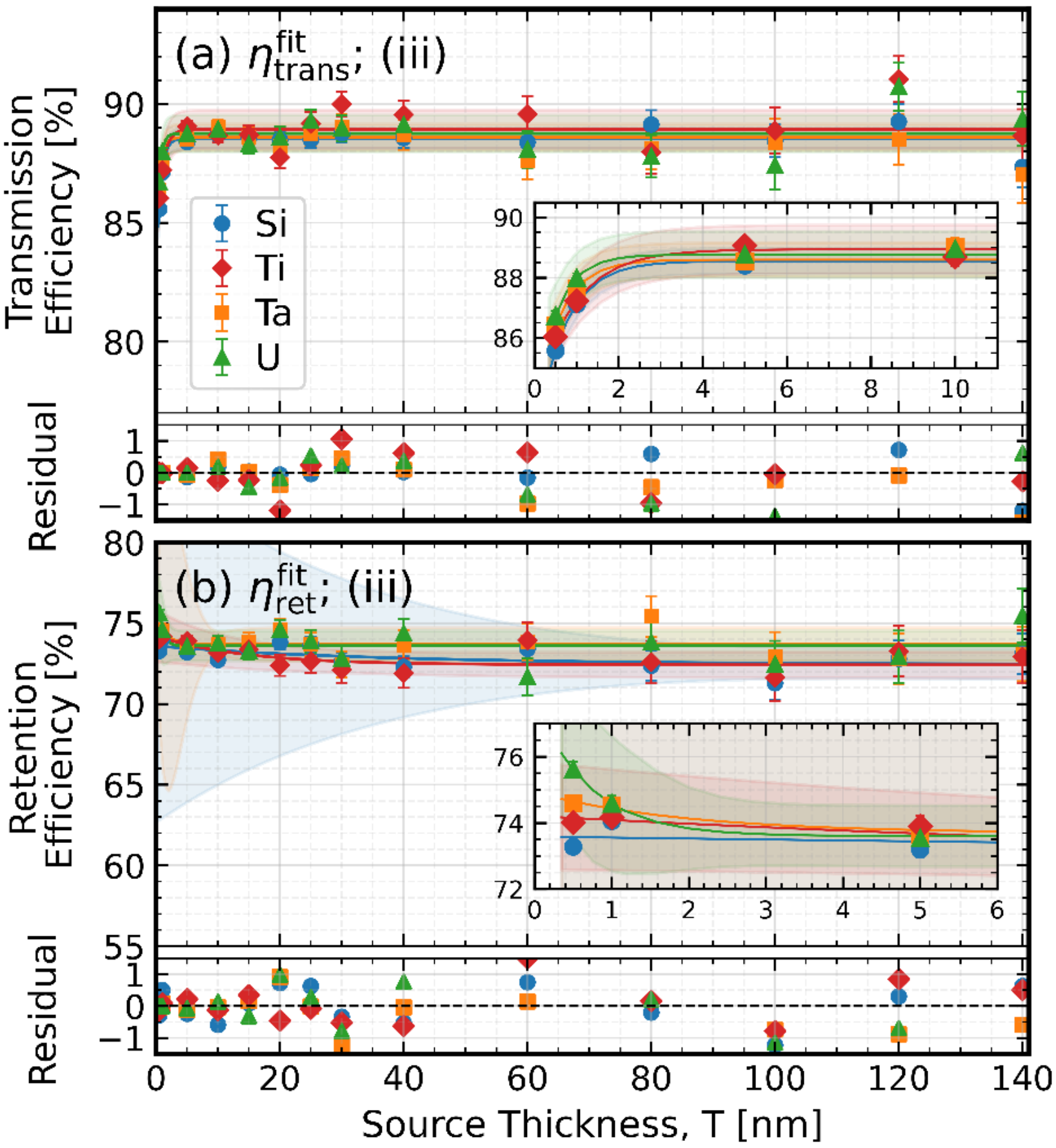

**Figure S9:** Simulated $^{224}Ra$ recoil transmission and retention efficiencies as functions of $^{239}Pu$ source thickness for Si, Ti, Ta, and U substrates, with corresponding fitted models. (a) Conditional transmission efficiency. (b) Conditional retention efficiency. Insets expand the small source-thickness region to show substrate dependence. Residuals show deviations between simulated points and fitted models; the $\pm 1\sigma$ predictive uncertainty bands combine propagated parameter uncertainty and residual scatter in quadrature. Fitted data were obtained using configuration (iii), described in Appendix A.1, with the ZBL collision treatment omitted, the Geant4 nuclear-stopping process explicitly enabled and multiple scattering retained. Legend applies to all plots.

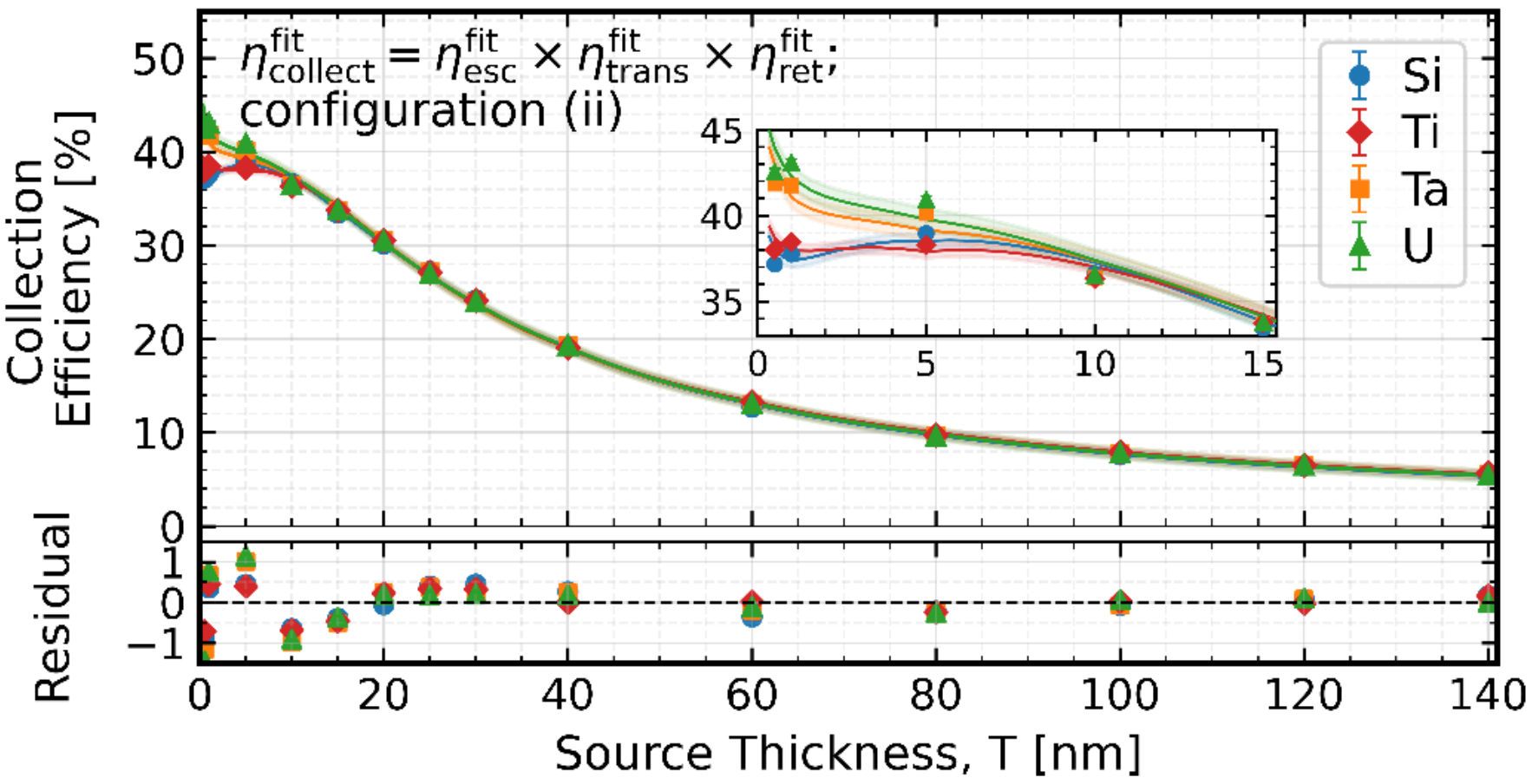

**Figure S10:** Simulated total $^{224}Ra$ recoil collection efficiency as a function of $^{239}Pu$ source thickness for Si, Ti, Ta, and U substrates, with fitted models. Total collection efficiencies are modelled as the product of the fitted escape, transmission, and retention efficiencies. The inset expands the small source-thickness region. Residuals show deviations between simulated points and the fitted model; the $\pm 1\sigma$ predictive uncertainty bands combine propagated component-parameter uncertainty and residual scatter in quadrature. Fitted data were obtained using configuration (ii), described in Appendix A.1, which employs ZBL-screened Coulomb interatomic scattering for low-energy ions, with multiple scattering and the Geant4 nuclear-stopping process disabled.

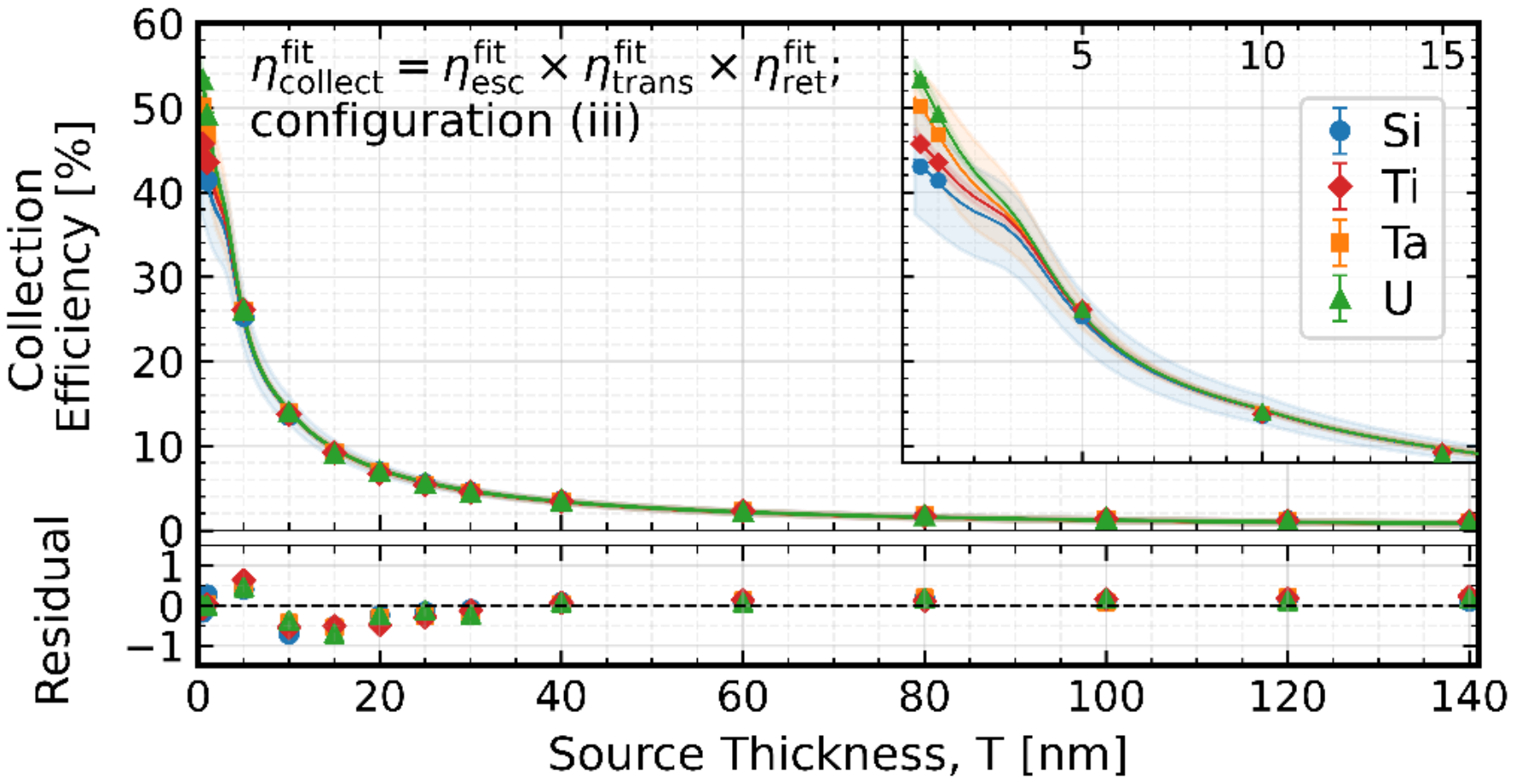

**Figure S11:** Simulated total $^{224}Ra$ recoil collection efficiency as a function of $^{239}Pu$ source thickness for Si, Ti, Ta, and U substrates, with fitted models. Total collection efficiencies are modelled as the product of the fitted escape, transmission, and retention efficiencies. The inset expands the small source-thickness region. Residuals show deviations between simulated points and the fitted model; the $\pm 1\sigma$ predictive uncertainty bands combine propagated component-parameter uncertainty and residual scatter in quadrature. Fitted data were obtained using configuration (iii), described in Appendix A.1, with the ZBL collision treatment omitted, the Geant4 nuclear-stopping

process explicitly enabled and multiple scattering retained.

**Table S7:** Residual summary between the experimental total $^{224}$Ra recoil collection efficiency from $^{228}$Th-spiked $^{239}$Pu sources of defined thickness on a Si substrate and the fitted model's total $^{224}$Ra recoil collection efficiency prediction at each experimental thickness. Fitted data were obtained using configuration (ii), described in Appendix A.1, which employs ZBL-screened Coulomb interatomic scattering for low-energy ions, with multiple scattering and the separate Geant4 nuclear-stopping process disabled.

| Experimental source thickness [nm] | Combined uncertainty [pp] | Residual [pp] | Standardised residual [a.u.] |
| --- | --- | --- | --- |
| 6.4(9) | 4.32 | -5.11 | -1.18 |
| 15.2(12) | 2.25 | -14.96 | -6.66 |
| 24.7(23) | 5.54 | -3.40 | -0.61 |
| 45(4) | 1.87 | -6.22 | -3.34 |
| 100(10) | 1.24 | -2.88 | -2.33 |
| 115(9) | 2.29 | -2.39 | -1.04 |
| 149(13) | 1.09 | -0.48 | -0.44 |

**Table S8:** Residual summary between the experimental total $^{224}$Ra recoil collection efficiency from $^{228}$Th-spiked $^{239}$Pu sources of defined thickness on a Si substrate and the fitted model's total $^{224}$Ra recoil collection efficiency prediction at each experimental thickness. Fitted data were obtained using configuration (iii), described in Appendix A.1, with the ZBL collision treatment omitted, the separate Geant4 nuclear-stopping process explicitly enabled and multiple scattering retained.

| Experimental source thickness [nm] | Combined uncertainty [pp] | Residual [pp] | Standardised residual [a.u.] |
| --- | --- | --- | --- |
| 6.4(9) | 5.48 | +13.15 | +2.40 |
| 15.2(12) | 2.36 | +9.30 | +3.93 |
| 24.7(23) | 5.38 | +17.71 | +3.29 |
| 45(4) | 1.22 | +7.92 | +6.47 |
| 100(10) | 0.86 | +3.70 | +4.31 |
| 115(9) | 2.21 | +3.22 | +1.46 |
| 149(13) | 0.92 | +3.75 | +4.07 |